\documentclass[transmag,journal]{IEEEtran}
\usepackage[utf8]{inputenc}
\usepackage[T1]{fontenc}

\usepackage[hidelinks]{hyperref}
\usepackage{orcidlink}
\usepackage{csquotes}

\usepackage{amssymb}
\usepackage{upgreek}
\usepackage{siunitx}
\DeclareSIUnit{\euro}{\text{€}}
\DeclareSIUnit{\dbm}{\ifmmode\textrm{dBm}\else\text{dBm}\fi}
\DeclareSIUnit{\bit}{\ifmmode\textrm{bit}\else\text{bit}\fi}
\DeclareSIUnit{\ohm}{\ensuremath{\Omega}}
\DeclareSIUnit{\sccm}{\ifmmode\textrm{sccm}\else\text{sccm}\fi}
\DeclareSIUnit\bar{bar}
\DeclareSIUnit\angstrom{\protect \text {Å}}
\DeclareSIQualifier\rms{rms}
\DeclareSIQualifier\peak{p}
\DeclareSIQualifier\ptp{pp}
\DeclareRobustCommand*\_{\ifmmode\expandafter\textrm\else\textunderscore\fi}
\newcommand*{\diff}{\ensuremath{\mathop{}\!\mathrm{d}}}
\newcommand*{\dd}[3][]{%
 \ifstrempty{#1}{%
  \frac{\diff#2}{\diff#3}%
 }{%
  \frac{\diff^{#1}#2}{\diff{#3}^{#1}}%
 }
}
\newcommand*{\Nnums}{\ensuremath{\mathbb{N}}}
\renewcommand*{\j}{\ensuremath{\mathrm{j}}}

\newcommand{\figref}[1]{\mbox{Figure~\ref{#1}}}
\newcommand{\subfigref}[2]{\mbox{\figref{#1}{#2}}}
\newcommand{\subfigcaptionref}[1]{(\textbf{#1})}
\newcommand{\secref}[1]{\mbox{Section~\ref{#1}}}

\usepackage[acronym,nonumberlist,toc,nopostdot]{glossaries} % Import glossary package
\newacronym{AC}{AC}{alternating-current}
\newacronym{DC}{DC}{direct-current}
\newacronym{RF}{RF}{radio-frequency}
\newacronym{AM}{AM}{amplitude modulation}

\newacronym[plural=PCBs]{PCB}{PCB}{printed circuit board}
\newacronym[plural=CPWs]{CPW}{CPW}{coplanar waveguide}
\newacronym[plural=ADCs]{ADC}{ADC}{analog-to-digital converter}
\newacronym[plural=LNAs]{LNA}{LNA}{low noise amplifier}

\newacronym[plural=SWs]{SW}{SW}{spin-wave}
\newacronym{FV}{FV}{forward-volume}

\newacronym{SPI}{SPI}{serial peripheral interface}
\newacronym{VISA}{VISA}{virtual instrument software architecure}
\newacronym{SCPI}{SCPI}{standard commands for programmable instruments}
\newacronym{USBTMC}{USBTMC}{USB test and measurement class}

\newacronym{ADS}{ADS}{Keysight Advanced Design System}

\newacronym[plural=VNAs]{VNA}{VNA}{vector network analyzer}
\newacronym[plural=DUTs]{DUT}{DUT}{device under test}
\newacronym{TOSM}{TOSM}{Through-Open-Short-Match}
\newacronym{FDR}{FDR}{frequency domain reflectometry}
\newacronym{DFT}{DFT}{discrete Fourier transform}
\newacronym{FER}{FER}{fixture electrical requirement}

\newacronym{ENIG}{ENIG}{Electroless Nickel Immersion Gold}
\newacronym{YIG}{YIG}{Yttrium Iron Garnet}
\newacronym{GGG}{GGG}{Gadolinium Gallium Garnet} % load the glossary.tex file
\glsdisablehyper

\definecolor{TUMBlue}        {RGB/cmyk}{  0,101,189 / 1.  ,0.43,0.  ,0.  }
\definecolor{TUMWhite}       {RGB/cmyk}{255,255,255 / 0.  ,0.  ,0.  ,0.  }
\definecolor{TUMBlack}       {RGB/cmyk}{  0,  0,  0 / 0.  ,0.  ,0.  ,1.  }

\definecolor{TUMBlueDark}    {RGB/cmyk}{  0, 82,147 / 1.  ,0.54,0.04,0.19}
\definecolor{TUMBlueDarker}  {RGB/cmyk}{  0, 51, 89 / 1.  ,0.57,0.12,0.7 }
\definecolor{TUMGrayDark}    {RGB/cmyk}{ 88, 88, 90 / 0.  ,0.  ,0.  ,0.8 }
\definecolor{TUMGray}        {RGB/cmyk}{156,157,159 / 0.  ,0.  ,0.  ,0.5 }
\definecolor{TUMGrayLight}   {RGB/cmyk}{217,218,219 / 0.  ,0.  ,0.  ,0.2 }

\definecolor{TUMGreen}       {RGB/cmyk}{162,173,  0 / 0.35,0.  ,1.  ,0.2 }
\definecolor{TUMOrange}      {RGB/cmyk}{227,114, 34 / 0.  ,0.65,0.95,0.  }
\definecolor{TUMIvory}       {RGB/cmyk}{218,215,203 / 0.03,0.04,0.14,0.08}
\definecolor{TUMBlueLight}   {RGB/cmyk}{100,160,200 / 0.65,0.19,0.01,0.04}
\definecolor{TUMBlueLighter} {RGB/cmyk}{152,198,234 / 0.42,0.09,0.  ,0.  }

\definecolor{TUMExtViolet}   {RGB/cmyk}{105,  8, 90 / 0.5 ,1.  ,0.  ,0.4 }
\definecolor{TUMExtNavy}     {RGB/cmyk}{ 15, 27, 95 / 1.  ,1.  ,0.  ,0.4 }
\definecolor{TUMExtTeal}     {RGB/cmyk}{  0,119,138 / 1.  ,0.03,0.3 ,0.3 }
\definecolor{TUMExtForest}   {RGB/cmyk}{  0,124, 48 / 1.  ,0.  ,1.  ,0.2 }
\definecolor{TUMExtLime}     {RGB/cmyk}{103,154, 29 / 0.6 ,0.  ,1.  ,0.2 }
\definecolor{TUMExtYellow}   {RGB/cmyk}{255,220,  0 / 0.  ,0.1 ,1.  ,0.  }
\definecolor{TUMExtGoldenrod}{RGB/cmyk}{249,186,  0 / 0.  ,0.3 ,1.  ,0.  }
\definecolor{TUMExtPumpkin}  {RGB/cmyk}{214, 76, 19 / 0.  ,0.8 ,1.  ,0.1 }
\definecolor{TUMExtRed}      {RGB/cmyk}{196,  7, 27 / 0.1 ,1.  ,1.  ,0.1 }
\definecolor{TUMExtMaroon}   {RGB/cmyk}{156, 13, 22 / 0.  ,1.  ,1.  ,0.4 }

\usepackage{circuitikz}
\tikzset{
 every picture/.append style={
 font=\footnotesize\sffamily
 }
}
\usetikzlibrary{decorations.pathmorphing}
\usetikzlibrary{arrows.meta}
\usetikzlibrary{positioning}
\ctikzset{european}
\ctikzset{american inductors}
\ctikzset{straight voltages}

\newlength{\MainTextWidth}
\usepackage[backend=biber,urldate=comp,maxnames=3,style=ieee,citestyle=numeric-comp]{biblatex}
\newrefcontext[sorting=none]
\begin{document}

\onecolumn

% title and author information
\title{Standalone Hybrid Magnonic Module with Diode-Based Readout}
\author{
    \IEEEauthorblockN{
        Maximilian Hofschen\IEEEauthorrefmark{1}\,\orcidlink{0009-0003-3726-5862},
        Johannes Greil\IEEEauthorrefmark{1}\,\orcidlink{0009-0009-5693-7736},
        Markus Becherer\IEEEauthorrefmark{1}\,\orcidlink{0000-0002-1291-8877}
    }
    \IEEEauthorblockA{\IEEEauthorrefmark{1}School of Computation, Information and Technology, Technical University of Munich, Germany}
}

\IEEEtitleabstractindextext{%
\begin{abstract}
Magnonic systems promise compact, energy-efficient analog signal processing at gigahertz frequencies, yet most experiments still rely on bulky, costly laboratory instrumentation. Here, we close this gap with a standalone hybrid magnonic module that packages a magnonic Yttrium Iron Garnet chip, a permanent magnet, a broadband diode-based power detector for RF-to-DC conversion, and a microcontroller interface into a \num{6}x\num{3}x\qty{4}{\centi\metre} package built entirely from commercially available components. A low-noise amplifier combined with a compact full-wave power detector enables direct amplitude-based readout of spin-wave signals down to \qty{-65}{\dbm} with minimal circuit complexity, while the whole system is powered and controlled via a single USB connection. Measurements across spin-wave channels of different geometries confirm the concept and reveal that electromagnetic crosstalk, dominated by hand-bonded interconnects, rather than the signal chain itself, limits the detectable signal. The presented architecture offers a scalable, flexible, and accessible pathway for integrating magnonic devices into conventional electronic systems, and it serves as a low-cost platform for multi-input-multi-output magnonic experiments.
\end{abstract}
}

\maketitle

\section{Introduction}

Conventional computing and signal-processing systems rely on electric charges to encode and process information. While CMOS technology has enabled highly integrated systems, many applications require operations that are not efficiently implementable with binary logic gates, such as neural networks~\cite{Papp-NeutralNetwork,Guo-Neuron}, leading to overhead in circuit complexity, energy consumption, and latency. Here, analog computing and signal-processing approaches that leverage the underlying physics of the information carrier, such as magnons, can offer significant advantages. Magnonic devices exploit \glspl{SW} - collective precessional excitations of electron spins in magnetic materials - which can exhibit linear or nonlinear dynamics suitable for computing, signal processing, or \gls{RF} applications. At gigahertz frequencies, \glspl{SW} possess wavelengths in the low-micrometer range, far smaller than those of electromagnetic waves in conventional media, enabling compact device footprints and intrinsically energy-efficient operation~\cite{Mahmoud-SWC,Connelly-TDs,Barman-Roadmap2021,Flebus-RM2024,Gubbiotti-RM3D}.

Motivated by these advantages, research efforts have focused on the realization of \gls{SW}-based \gls{RF}~\cite{Greil-MandMEMS,Cocconcelli-MEMS-CoFeB,Wang-ID,Zenbaa-ID-RF} and computing devices~\cite{Zenbaa-ID-Gates,Mahmoud-Gates,Mahmoud-FullAdder}, including on-chip spectrometers~\cite{Papp-RowlandCircle,Papp-RowlandCircleSim,Greil-RowlandCircle} and neuromorphic systems~\cite{Papp-NeutralNetwork,Guo-Neuron}. To date, however, most experimental demonstrations rely on laboratory-grade characterization techniques such as time-resolved magneto-optical Kerr effect microscopy~\cite{Barman-trMOKE}, Brillouin light scattering~\cite{Sebastian-BLS}, and electrical network and spectral analysis. While these methods provide detailed insight into \gls{SW} physics, their size, complexity, and cost make them unsuitable for practical device implementation and suboptimal for compact multi-input-multi-output experiments.

Lifting magnonic devices from functional validation to higher integration levels thus requires embedding \gls{SW} devices into a compact, application-oriented platform with electrical interfaces. In this work, we present a standalone, handheld hybrid magnonic module comprising an active magnonic chip carrier with integrated power-detection circuitry, a permanent magnet, and a microcontroller interface. We introduce a compact, full-wave power detector with an analytical model and a difference-based measurement scheme for sensitive broadband power readout, and we benchmark the complete module using a custom-designed YIG chip featuring 25 \gls{SW} channels with varying geometries. This chip enables systematic study of the module's detection limits and identification of electromagnetic crosstalk as the main performance limit. By leveraging scalable \gls{PCB} technology and commercially available low-cost components, the proposed approach offers a practical pathway towards compact and flexible hybrid magnonic modules, both for future commercial adoption and for experiments under application-related conditions.

\section{Hybrid Magnonic Module Architecture}

\begin{figure}[t!]
  \centering
  \includegraphics{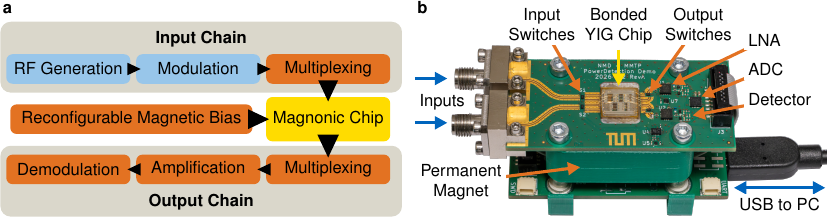}
  \caption{\textbf{Concept and realization of a hybrid magnonic module.} \subfigcaptionref{a} highlights an exemplary general-purpose hybrid magnonic module architecture, which consists of a complete signal chain for the input and output signals of a magnonic device. The architecture also includes both the magnetic bias field for the magnonic device and the control of reconfigurability through MEMS actuators, currents, or piezoelectric elements. The realized standalone demonstrator \subfigcaptionref{b} implements the building blocks shown in orange and uses a permanent magnet housed in plastic to bias the YIG chip in the FV configuration. The active magnonic chip carrier hosts two identical signal chains, each consisting of a 1-to-2 multiplexer on the input side and a 2-to-1 multiplexer on the output side~\cite{Infineon-BGS12WN6}, a LNA~\cite{MiniCircuits-TSY83LN}, a broadband diode-based power detection circuit for demodulation~\cite{Infineon-BAT15}, and an on-board analog-to-digital converter~\cite{TI-ADS131M02}. The active magnonic chip carrier is controlled and supplied by a Raspberry Pi Pico 2 microcontroller~\cite{RaspberryPi-Pico2}, which is placed on the daughter board below the magnet and communicates with a host computer via USB. The RF input signal is provided externally for this exemplary demonstration.}
  \label{fig:hybrid-magnonic-module}
\end{figure}

\subsection{Concept}

To enable the integration of magnonic devices into future systems, a platform centered on the magnonic chip is required, providing all necessary peripheral functionalities and communication interfaces for upstream and downstream components. This technological platform can be used to design application-tailored hybrid magnonic modules that perform specific signal-processing or computing tasks. The platform can also be used to build modules for experimental purposes, easing the requirements for laboratory-grade instrumentation. \subfigref{fig:hybrid-magnonic-module}{a} shows an exemplary architecture of such a hybrid magnonic module, which consists of a complete signal chain for the input and output signals of a magnonic device, as well as the static magnetic bias field. For the input, two cases need to be distinguished. In the first case, which the realized demonstrator targets, the input signal is an analog signal, which is ready to be processed by the magnonic device, like in \gls{RF} delay lines or phase shifters~\cite{Greil-MandMEMS,Cocconcelli-MEMS-CoFeB} or \gls{RF} signal processing devices~\cite{Papp-RowlandCircle,Papp-RowlandCircleSim,Greil-RowlandCircle,Wang-ID,Zenbaa-ID-RF}. In the other case, the input signal is digital and needs to be converted first. This case requires an \gls{RF} signal source and a modulator in the input signal chain. In both cases, additional signal conditioning, such as amplification, filtering, and multiplexing, may be required before the signal is fed into the magnonic device. The magnonic device's output is an \gls{RF} signal that may also require multiplexing and signal conditioning before further processing. For many applications, the output signal needs to be demodulated to extract the information. Lastly, this information needs to be converted into a suitable format for the next system component. In addition to the signal chain, the module can provide the static magnetic bias field for the magnonic chip and also control potential reconfigurability of the magnonic device, for instance via MEMS actuators~\cite{Greil-MandMEMS,Cocconcelli-MEMS-CoFeB}, currents~\cite{Zenbaa-ID-Gates,Zenbaa-ID-RF} or piezoelectric elements~\cite{Sadovnikov-Straintronic-Coupler}.

\subsection{Demonstrator Realization}

For this work, the building blocks depicted in orange in \subfigref{fig:hybrid-magnonic-module}{a} are implemented in a compact form-factor hybrid magnonic module as shown in \subfigref{fig:hybrid-magnonic-module}{b}. The module consists of an active magnonic chip carrier with two identical signal chains, a permanent magnet, and a microcontroller board at the bottom. The active magnonic chip carrier hosts a custom-designed magnonic chip for platform benchmarking, as discussed in \secref{sec:benchmarking}. Both signal chains utilize two \gls{RF} 2-to-1 switches~\cite{Infineon-BGS12WN6} for multiplexing. This allows for switching between two simultaneously bonded channels of the magnonic chip. After the output switch, the signal is amplified by a \qty{20}{\decibel} \gls{LNA}~\cite{MiniCircuits-TSY83LN} before being fed into the broadband power detection circuit, which acts as the demodulator for the amplitude-encoded output signal. The output of the power detection circuit is digitized by a 24-bit simultaneous sampling programmable-gain \gls{ADC}~\cite{TI-ADS131M02}. Underneath the active magnonic chip carrier, an out-of-plane permanent magnet provides the required magnetic field for the magnonic chip. The \gls{ADC} and other peripherals on the active magnonic chip carrier are connected to the daughter board below the magnet. The Raspberry Pi Pico 2 microcontroller~\cite{RaspberryPi-Pico2} controls the module and is accessible via USB. In total, the module exposes two interfaces: two \gls{RF} input signal ports and a USB interface for power supply and data transfer. Such a configuration would be, for instance, suitable for a multi-output magnonic spectrometer device~\cite{Papp-RowlandCircle,Papp-RowlandCircleSim,Greil-RowlandCircle}.

\subsection{Demodulation with Diode-Based Power Detection}

\begin{figure}[b!]
  \centering
  \includegraphics{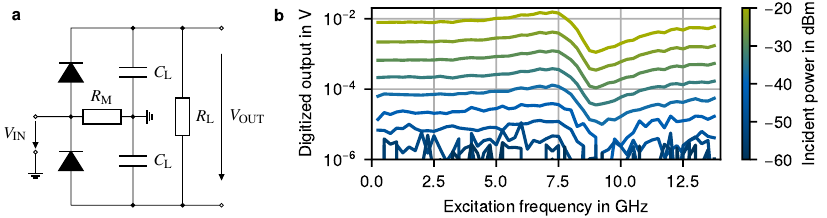}
  \caption{\textbf{Circuit diagram and characteristics of the power detector.} \subfigcaptionref{a} shows the schematic of the full-wave rectifier circuit with \gls{RF} input signal $V_\_{IN}$ and differential output voltage $V_\_{OUT}$ for power detection. The resistors $R_\_{M}$ and $R_\_{L}$ are used for input impedance matching and loading the circuit's output, respectively. The load capacitances $C_\_{L}$ accumulate charge in response to the input signal, providing a DC output signal. \subfigcaptionref{b} shows the measured frequency response of the power detection circuit utilizing the difference-based measurement approach. The output voltage $V_\_{OUT,DC}$ is measured for input power levels between \qty{-20}{\dbm} and \qty{-60}{\dbm} in steps of \qty{5}{\decibel} with an \gls{ADC}~\cite{TI-ADS131M02}.}
  \label{fig:module-power-detection}
\end{figure}

As seen in \figref{fig:hybrid-magnonic-module}, demodulation of the output signal is a key peripheral functionality of the technology platform, as downstream modules, especially in signal processing and computing applications, typically do not process the \gls{RF} output signals of magnonic devices directly. For devices that use amplitude-encoded information, demodulation can be achieved with a simple power-detection circuit that converts the \gls{RF} signal to a \gls{DC} voltage. Compatible devices are, for instance, any interference-based \gls{SW} devices, which determine the result of the operation from the amplitude of the \gls{SW} signal at a given location~\cite{Papp-RowlandCircle,Papp-RowlandCircleSim,Greil-RowlandCircle,Papp-NeutralNetwork,Guo-Neuron,Zenbaa-ID-Gates,Wang-ID,Zenbaa-ID-RF,Kozhevnikov-Holographic}.

The realized power detection circuit with a \gls{PCB} footprint of \qty{3}{\milli\metre} by \qty{3.3}{\milli\metre} is a full-wave rectifier with differential \gls{DC} output, as shown in \subfigref{fig:module-power-detection}{a}. It is intentionally designed to be simple, compact, broadband, and based on low-cost commercially available components. The circuit is based on a Schottky diode, which is commonly used for power detection due to its inertialess current conduction up to the \unit{\tera\hertz}-regime~\cite{Hartnagel-Fundamentals}, enabling operation with minimal parasitic reactance~\cite{Thumm-HF-MST}. This work utilizes a commercial Schottky diode~\cite{Infineon-BAT15} in combination with a \qty{50}{\ohm} input matching resistor $R_\_{M}$, two \qty{1}{\nano\farad} output capacitors $C_\_{L}$ and a \qty{100}{\kilo\ohm} load resistor $R_\_{L}$. The sinusoidal input signal with amplitude $A_\_{IN}$ is fed into the circuit from the left. Using the Shockley model~\cite{Reisch-HL-Bauelemente} for the diode, a second-order analytical solution for the differential \gls{DC} output voltage $V_\_{OUT,DC}$ can be derived through a quasi-static approach, which is described in Appendix D. The resulting output voltage is approximated by

\begin{equation}
 V_\_{OUT,DC} \propto R_\_{L}I_\_{S} \left(\frac{A_\_{IN}}{T}\right)^2 \propto R_\_{L}I_\_{S} \frac{P_\_{IN}}{T^2} = \kappa P_\_{IN}
\label{eq:pd-output-voltage-simplified}
\end{equation}

for input power levels lower than $P_\_{IN}=\qty{-20}{\dbm}$ with the load resistance $R_\_{L}$, the reverse saturation current of the diode $I_\_{S}$, the absolute diode temperature $T$ and the proportionality constant $\kappa$.

Fundamentally, sensing small input powers thus requires accurate sensing of small output voltages, which is challenging. For this work, a difference-based measurement approach is used to increase the sensitivity of the power detection circuit and to reduce the effect of DC offsets arsing in the circuit due to non-idealities, for instance, of the \gls{ADC}. First, the power detector is supplied with a known reference input power level, which is measured and stored. Second, the power detector is supplied with the input signal of interest, and the output voltage is measured. The difference between the two measurements then relates to the difference in input power levels, which can be used to derive the absolute input power level of the signal of interest. To allow this derivation, the proportionality constant $\kappa$ between the input power and the output voltage needs to be determined. This is achieved by measuring the output voltage for an input power sweep and fitting the results to the analytical model of the difference-based approach. The exact scheme is described in more detail in Appendix E.

To validate the analytical results, the circuit is manufactured on a small \gls{PCB} with an \gls{RF} input and the same on-board \gls{ADC} for digitization as utilized for the active magnonic chip carrier. For the measurements, the input signal is generated by an \gls{RF} signal generator, which is calibrated using a spectrum analyzer to ensure accurate input power levels. The output voltage is measured by the on-board differential \gls{ADC} for input power levels between \qty{-20}{\dbm} and \qty{-60}{\dbm} in steps of \qty{5}{\decibel}. Throughout this work, the Texas Instruments ADS131M02~\cite{TI-ADS131M02} is used as \gls{ADC}. It is configured in global-chop mode with an oversampling rate of \num{16384}, internal gain of \num{32}, and conversion clock rate of \qty{8192}{\kilo\hertz}. For each measurement point, \num{10} samples are averaged on the microcontroller. This yields a measurement time per point of \qty{120}{\milli\second}, which is not further optimized in this work. The measured frequency response of the power detection circuit is shown in \subfigref{fig:module-power-detection}{b}. The results show a flat response up to \qty{7.5}{\giga\hertz}, followed by a decrease in sensitivity, and a second plateau starting at \qty{12}{\giga\hertz}. The measured output voltage is in good agreement with the analytical solution, as it follows the expected \qty{10}{\decibel} per decade relationship for input power levels below \qty{-20}{\dbm}. The power detection of the realized circuit is limited to \qty{-50}{\dbm} of input power as shown in \subfigref{fig:module-power-detection}{b}, which is not a physical limit but due to the noise floor and the chosen voltage sensing scheme, which uses a cost-effective, small-form-factor \gls{ADC}~\cite{TI-ADS131M02}.

The active magnonic chip carrier combines the power detection circuit with a fixed-gain \gls{LNA}~\cite{MiniCircuits-TSY83LN} to reduce the detectable input power down to \qty{-65}{\dbm}, which is sufficient for the intended application. In this case, the \qty{20}{\decibel} amplification yields a sensitivity improvement of \qty{15}{\decibel} compared to the power detection circuit alone, as the multiplexing circuit, \gls{RF} traces, and bond wires introduce additional losses of about \qty{5}{\decibel} on the active magnonic chip carrier.

\section{Active Magnonic Chip Carrier Benchmarking with a YIG Chip}
\label{sec:benchmarking}

\begin{figure}[b!]
  \centering
  \includegraphics{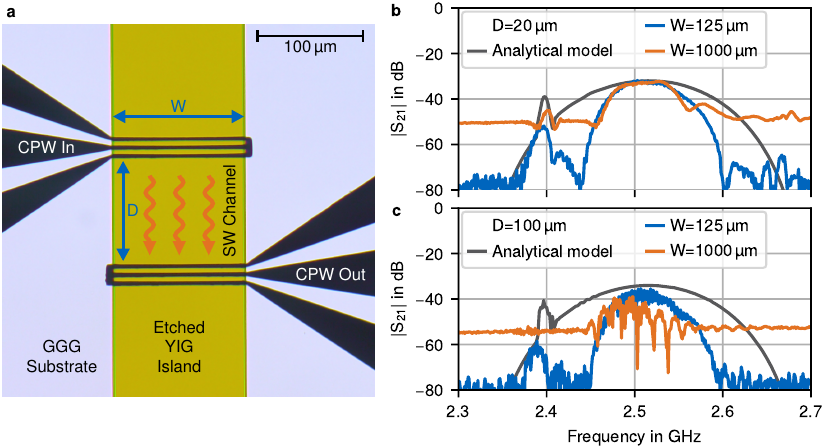}
  \caption{\textbf{Microscope image and transmission characteristics of the YIG chip.} \subfigcaptionref{a} depicts the \qty{100}{\micro\metre} propagation distance and \qty{125}{\micro\metre} wide SW channel on the manufactured YIG chip. The aluminum CPW structures are shown in black and are used to excite and detect SWs in the underlying yellow YIG island. \subfigcaptionref{b} and \subfigcaptionref{c} show the transmission parameters for four different SW channels on the chip, which are measured using a calibrated VNA with GSG wafer probes and an out-of-plane magnetic field fine-tuned near \qty{250}{\milli\tesla} to reach the target center frequency of \qty{2.5}{\giga\hertz} in FV configuration. The channels were excited with an input power of \qty{-15}{\dbm} at the input CPW. The analytical model uses \qty{251.3}{\milli\tesla} and is described in more detail in Appendix A. Both the measurement and the analytical model show two peaks, which can be attributed to the \gls{SW} thickness modes $n=0$ and $n=1$.}
  \label{fig:yig-chip-vna}
\end{figure}

For the feasibility study of the realized hybrid magnonic module, a \gls{YIG} chip is used. This chip features 25 different \gls{SW} channels with varying propagation distances between \qty{20}{\micro\metre} and \qty{100}{\micro\metre}, and varying channel widths from \qtyrange{125}{1000}{\micro\metre}, to test the module's detection limits. As the goal of the chip is to validate the active magnonic chip carrier, these channels are kept simple and do not include any structures or reconfigurable elements for signal processing or computing. The channels are excited and read out by \gls{CPW} transducers with \qty{4.3}{\micro\metre} wide signal and ground lines, which are separated by \qty{3.5}{\micro\metre} gaps as shown in \subfigref{fig:yig-chip-vna}{a}. In addition to the \gls{SW} channels, two purely electromagnetic \qty{50}{\ohm} \gls{CPW} transmission lines are included in the chip design to enable the difference-based measurement approach, serving as a reference for the \gls{SW} channels. To reach the \qty{50}{\ohm} characteristic impedance on a \gls{GGG} substrate ($\epsilon_\_{r}=12$ \cite{Connelly-GGG}), the signal conductor is \qty{100}{\micro\metre} wide and the gap to the ground lines is \qty{60}{\micro\metre}. The chip uses a common-ground approach, meaning all grounds are connected via a single large ground plane outside the \gls{SW} channels.

The chip is fabricated on a \qty{500}{\micro\metre} thick \gls{GGG} substrate. The \qty{485}{\nano\metre} thick \gls{YIG} film is deposited by \gls{RF} magnetron sputtering at a base pressure of \qty{3e-7}{\milli\bar} and a working pressure of \qty{8}{\micro\bar} in an Ar plasma with a flow of \qty{25}{\sccm} and an RF power of \qty{100}{\watt}, yielding a growth rate of \qty{8.5}{\nano\metre\per\minute}. The amorphous \gls{YIG} film is patterned via optical lithography and wet-chemical etching in a solution of $H_3PO_4:HNO_3:CH_3COOH:H_2O=(80:5:5:10)\%$ (TechniEtch Al80) at \qty{45}{\celsius} with an etch rate of \qty{0.87}{\nano\metre\per\s}. Afterwards, the structured \gls{YIG} islands are recrystallized at \qty{700}{\celsius} for \qty{4}{\hour} in an oxidation furnace under a slight oxygen flow of \qty{0.5}{\liter\per\minute}. Heating is performed at \qty{10}{\celsius\per\minute}, while controlled cooling is critical for the film quality and carried out at \qty{2}{\celsius\per\minute} down to \qty{400}{\celsius} and subsequently at \qty{1}{\celsius\per\minute} to room temperature. Broadband flip-chip ferromagnetic resonance measurements confirm that the etching process does not alter the magnetic properties compared to sputtered continuous films, yielding typical values of $M_\_{eff}=\qty{134}{\kilo\ampere\per\meter}$ and a Gilbert damping of $\alpha_\_{G}=\num{4e-4}$. The  \qty{250}{\nano\metre} thick aluminum metallization for the transducers is thermally evaporated at \qty{5.5e-7}{\milli\bar} and \qty{4}{\angstrom\per\second} deposition rate and patterned by a optical lift-off lithography~\cite{Greil-RowlandCircle}.

In the following, the magnonic channels are excited in \gls{FV} configuration, as it allows for isotropic \gls{SW} propagation in the plane of the thin film~\cite{Stancil-SWs}, which is typically used for \gls{SW} interference-based applications~\cite{Papp-RowlandCircle,Papp-RowlandCircleSim,Greil-RowlandCircle,Papp-NeutralNetwork,Guo-Neuron,Zenbaa-ID-Gates,Mahmoud-Gates,Wang-ID,Zenbaa-ID-RF,Mahmoud-FullAdder}. Through the etched \gls{YIG} islands, the excitation of magnonic phenomena is limited to the desired channel areas, as seen in \subfigref{fig:yig-chip-vna}{a}, and thus prohibiting parasitic \gls{SW} excitations beneath the on-chip transmission lines and bond wires. The chip is measured in three configurations: bare die using wafer probes, a \gls{VNA}, and an electromagnet; wire-bonded to the active magnonic chip carrier in combination with the electromagnet; and integrated into the complete module using the active magnonic chip carrier and a permanent magnet.

\subsection{VNA Measurements}

The manufactured chip is tested before bonding to characterize the \gls{SW} channels. The chip is placed on top of a closed-loop-controlled electromagnet and probed with two \qty{150}{\micro\metre} pitch ground-signal-ground wafer probes. The probes are connected to a \gls{VNA}, which is calibrated with a short-open-load-through calibration substrate. The reference plane is therefore situated where later the bond wires will connect the magnonic chip to the active magnonic chip carrier. The magnetic field is fine-tuned near \qty{250}{\milli\tesla} to reach the target center frequency of \qty{2.5}{\giga\hertz}. The \gls{VNA} is set to \qty{-15}{\dbm} excitation power and \qty{1}{\kilo\hertz} resolution bandwidth. \subfigref{fig:yig-chip-vna}{b} and \subfigref{fig:yig-chip-vna}{c} show the raw transmission characteristics $\left|S_{21}\right|$ for the four corner case \gls{SW} channels on the chip. \subfigref{fig:yig-chip-vna}{b} compares the \qty{125}{\micro\metre} and \qty{1000}{\micro\metre} wide channels with \qty{20}{\micro\metre} propagation distance, while \subfigref{fig:yig-chip-vna}{c} compares the \qty{125}{\micro\metre} and \qty{1000}{\micro\metre} wide channels with \qty{100}{\micro\metre} propagation distance. All four channels show a main \gls{SW} passband with a center frequency of \qty{2.5}{\giga\hertz} and a narrow side passband at \qty{2.4}{\giga\hertz}, which both vanish for zero field as shown in Appendix B.

Both \subfigref{fig:yig-chip-vna}{b} and \subfigref{fig:yig-chip-vna}{c} include the transmission characteristic predicted by a simplistic analytical model~\cite{Kalinikos-Excitation,Lucassen-Meander-AESWS,Sushruth-FV-AESWS,Pirro-PhD,Greil-RowlandCircle,Kalinikos-Dispersion,Klingler-YIGexchange,Vlaminck-FV-IndModel}. The maximum excitation efficiency of the \gls{CPW} transducers is at \qty{0.37}{\radian\per\micro\metre} lateral wave number, which corresponds to a wavelength of \qty{17}{\micro\metre}. Due to the comparably thick \gls{YIG} film with \qty{485}{\nano\metre}, thickness modes in the \gls{YIG} film need to be considered. Appendix A shows that the first narrow peak is attributed to the $n=1$ thickness mode of the dispersion relation~\cite{Kalinikos-Dispersion}. The wider main peak in the \gls{SW} spectrum is the $n=0$ thickness mode. Although the transmission characteristics of the measured \gls{SW} channels and the analytical model differ due to the simplicity of the model, they are in good agreement for the positioning of both peaks in \subfigref{fig:yig-chip-vna}{b} and \subfigref{fig:yig-chip-vna}{c}. Appendix A provides the full derivation of the analytical model and discusses its limitations.

\begin{figure}[t!]
  \centering
  \includegraphics{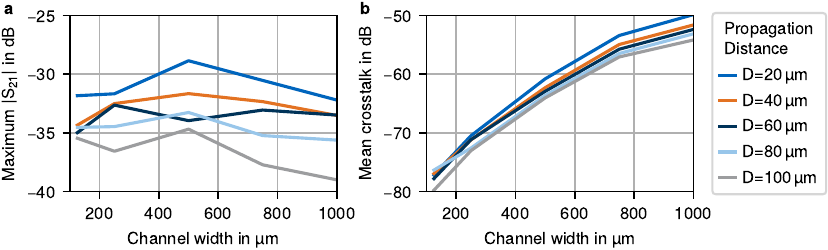}
  \caption{\textbf{Passband insertion loss and electromagnetic crosstalk comparison of all 25 SW channels.} \subfigcaptionref{a} shows the passband insertion loss of each SW channel on the chip, which relates here to the maximum $\left|S_{21}\right|$ value. The out-of-plane magnetic field is fine-tuned near \qty{250}{\milli\tesla} to reach the target center frequency of \qty{2.5}{\giga\hertz} in FV configuration. \subfigcaptionref{b} depicts the average $\left|S_{21}\right|$ between \qty{2.3}{\giga\hertz} and \qty{2.7}{\giga\hertz} in the case of no applied magnetic bias field.}
  \label{fig:vna-pb-ct}
\end{figure}

As the \gls{SW} channels are manufactured on the same chip, it is possible to compare their transmission characteristics to evaluate the influence of the geometrical parameters on \gls{SW} propagation and electromagnetic crosstalk. \subfigref{fig:vna-pb-ct}{a} compares the passband insertion loss of all 25 manufactured \gls{SW} channels by using the maximum magnitude of $\left|S_{21}\right|$. This metric shows only a slight influence of width and mainly depends on the propagation distance, due to higher \gls{SW} damping at longer propagation distances. The deviation in width is likely due to impedance mismatches, ohmic losses in the long transducers, and the fact that the shorter transducers are already sufficiently large to inject the incident power. This trend is also visible in \subfigref{fig:yig-chip-vna}{b} and \subfigref{fig:yig-chip-vna}{c}. \subfigref{fig:vna-pb-ct}{b} shows the mean insertion loss without an applied bias field for the channels, which corresponds to the pure electromagnetic coupling. Here, the influence of the distance between the transducers is negligible, as the wavelength of the electromagnetic waves is in the centimeter regime; thus, micrometer-scale spacing differences barely affect the coupling. However, the channel width significantly affects electromagnetic crosstalk, as it determines how long electromagnetic waves remain guided in proximity~\cite{Kohl-SW-Interference,Chumak-DelayLines,Greil-2ndSW}. According to \subfigref{fig:vna-pb-ct}{b}, the electromagnetic crosstalk can be reduced by up to \qty{25}{\decibel} by choosing short transducers. As seen in \subfigref{fig:yig-chip-vna}{b} and \subfigref{fig:yig-chip-vna}{c}, this change can make the difference between crosstalk modulated \gls{SW} passbands for \qty{1000}{\micro\metre} wide channels and clean \gls{SW} passbands for \qty{125}{\micro\metre} wide channels. While time-domain gating can be used during post-processing to remove electromagnetic crosstalk and recover the \gls{SW} spectrum, this technique is not viable for application devices. Appendix C includes an exemplary recovered \gls{SW} spectrum obtained via time-domain gating and Appendix B complements the results discussed with a comprehensive overview of all 25 manufactured channels.

\subsection{Active Magnonic Chip Carrier Measurements}
\label{subsec:benchmarking-amcc}

\begin{figure}[t!]
  \centering
  \includegraphics{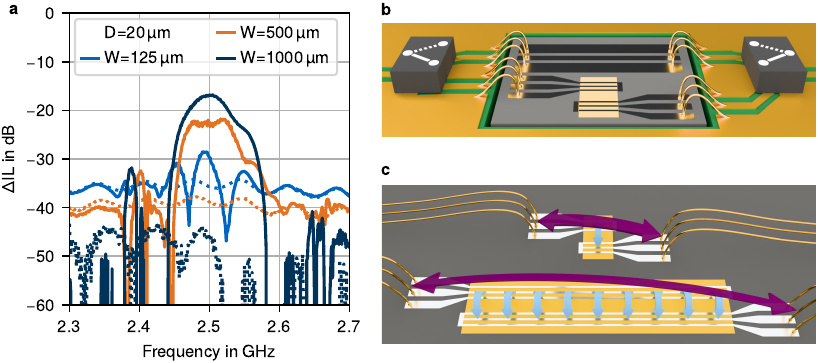}
  \caption{\textbf{Measured insertion loss difference between the reference channels and the \gls{SW} channels.} \subfigcaptionref{a} shows the measurements conducted with the active magnonic chip carrier for the SW channels with propagation distance \qty{20}{\micro\metre} for the channel widths \qty{125}{\micro\metre}, \qty{500}{\micro\metre}, and \qty{1000}{\micro\metre} with a magnetic bias field fine-tuned near \qty{250}{\milli\tesla} to reach the target center frequency of \qty{2.5}{\giga\hertz} in the FV configuration. The zero-field measurements are included as dashed lines. The active magnonic chip carrier is fed by a signal generator with \qty{-15}{\dbm}. In \subfigcaptionref{b}, the connection of the multiplexers to the SW channel and the reference transmission line are visualized. Each of the two independent circuits on the active magnonic chip carrier can be switched between the straight on-chip CPW and the corresponding magnonic channel under test, enabling the difference-based measurement scheme. \subfigcaptionref{c} depicts the crosstalk between the bond wires in violet and the crosstalk between the transducers in light blue for the channel widths \qty{125}{\micro\metre} and \qty{1000}{\micro\metre}. Note that \subfigcaptionref{b} and \subfigcaptionref{c} are not true-to-scale for illustrative purposes.}
  \label{fig:mmtp-selection}
\end{figure}

After the \gls{VNA} characterization, the same \gls{YIG} chip is glued into a milled pocket in the active magnonic chip carrier to test the ability of the board to detect \glspl{SW}. The two signal processing chains are connected to the corresponding channels on the \gls{YIG} chip through \qty{25}{\micro\metre} gold ball bonds. To enable the difference-based measurement approach, one multiplexing channel of each processing chain is constantly connected to one of the \qty{50}{\ohm} reference channels. Both reference channels show an insertion loss of \qty{1.25}{\decibel} when measured with the \gls{VNA} via the GSG wafer probes. The other multiplexing channel is connected to one \gls{SW} channel at a time. This yields the setup shown in \subfigref{fig:mmtp-selection}{b} for both signal-processing chains. Consequently, two distinct \gls{SW} channels can be measured simultaneously. To measure all available \gls{SW} channels, the chip must be re-bonded consecutively. For the following measurements, the board is mounted in the slit of a two-pole closed-loop-controlled electromagnet. The magnetic bias field is fine-tuned near \qty{250}{\milli\tesla} to achieve the same center frequency of \qty{2.5}{\giga\hertz} as in the probed \gls{VNA} experiment. The \gls{ADC} is configured with the same parameters as during system characterization. The switching for the difference-based measurement scheme is performed digitally by the microcontroller, which also reads out the \gls{ADC}. The on-board \glspl{LNA} are used to increase the detection limit to \qty{-65}{\dbm}. For each measurement, the proportionality constant $\kappa$ of the power detection circuit is determined via a power sweep of the reference channel, enabling measurement of the difference in insertion loss $\Delta IL = IL_\_{DUT} - IL_\_{REF}$ between the \gls{SW} channel under test $IL_\_{DUT}$ and the reference channel $IL_\_{REF}$.

\subfigref{fig:mmtp-selection}{a} depicts the difference-based measurements conducted with the active magnonic chip carrier for the propagation distance of \qty{20}{\micro\metre} for the \qty{125}{\micro\metre}, \qty{500}{\micro\metre}, and \qty{1000}{\micro\metre} wide \gls{SW} channels. All three \gls{SW} channels feature the main passband at \qty{2.5}{\giga\hertz}. The first narrow peak at \qty{2.4}{\giga\hertz} is visible for the \qty{1000}{\micro\metre} and \qty{500}{\micro\metre} channels, whereas it is almost completely masked by the electromagnetic crosstalk for the \qty{125}{\micro\metre} wide \gls{SW} channel. In general, for the bonded measurements with the active magnonic chip carrier, the trend that the narrower \gls{SW} channels exhibit more electromagnetic crosstalk than the wider \gls{SW} channels can be observed both in \subfigref{fig:mmtp-selection}{a} and in the overview over all measured \gls{SW} channels in Appendix B.

In comparison with the probed calibrated \gls{VNA} measurements shown in \subfigref{fig:yig-chip-vna}{b}, the measurements with the active magnonic chip carrier depicted in \subfigref{fig:mmtp-selection}{a} deviate significantly. This deviation can be attributed to two main factors. First, the signal chains cannot perform calibrated measurements. Thus, the peripheral systems introduce mismatches and reflections into the system, which a \gls{VNA} removes during post-processing using its calibration. Also, post-processing methods such as time-domain gating cannot be used because phase information is unavailable. Second, the chip is hand-bonded, with bonds up to \qty{5}{\milli\metre} in length due to the chip layout. Consequently, the bonds differ significantly, and the field is only loosely confined between the board and the chip. This reduces the comparability of the \gls{SW} channels and significantly increases the crosstalk. The variance in insertion loss in \subfigref{fig:mmtp-selection}{a} can be attributed mainly to the different bond-wire lengths and differing bonding quality, combined with missing impedance matching. Electromagnetic crosstalk generally follows the trend that narrower \gls{SW} channels exhibit greater coupling than wider \gls{SW} channels, which contrasts with the trend observed in the \gls{VNA} measurements. Here, the bond wires are accountable for the opposing trend. During the probed \gls{VNA} measurements, the electromagnetic signal is injected into the chip in a controlled and confined geometry via the wafer probes. This minimizes coupling between the two probes, so only the coupling between the transducers is relevant. This coupling is depicted in light blue in \subfigref{fig:mmtp-selection}{c}. The bond wires are rather uncontrolled, which enables significant coupling between the bonds as illustrated in violet in \subfigref{fig:mmtp-selection}{c}. This direct bond-to-bond coupling increases if the distance between the bond pads decreases. Therefore, narrower \gls{SW} channels exhibit larger bond-to-bond crosstalk, which is more significant than the transducer coupling in this case. Hence, the trend in electromagnetic crosstalk is reversed in the bonded measurements. This parasitic effect clearly indicates that the bonding scheme significantly influences magnonic device performance in integrated scenarios.

Nevertheless, \subfigref{fig:mmtp-selection}{a} proves the ability of the proposed signal processing chain to detect \glspl{SW} excited with \qty{-15}{\dbm} input power generated by a signal generator. Given the detection limit of \qty{-65}{\dbm}, the maximum detectable difference in insertion loss is $\qty{-65}{\dbm} - (\qty{-15}{\dbm}) = \qty{-50}{\decibel}$. Consequently, in this scenario, detection is limited not by the signal chain but by electromagnetic crosstalk. Thus, it is highly important to reduce the crosstalk in future designs.

\section{Standalone Hybrid Magnonic Module Demonstrator}
\label{sec:demonstrator}

The active magnonic chip carrier is combined with a permanent magnet and the microcontroller board to form a standalone demonstrator, as shown in \subfigref{fig:hybrid-magnonic-module}{b}. In contrast to the measurements in \secref{subsec:benchmarking-amcc}, which rely on a laboratory electromagnet, the module provides its own magnetic bias field. The module is connected to an \gls{RF} signal generator with \qty{-15}{\dbm} output power and to a computer via the microcontroller's USB connection, which also provides the required power of about \qty{1}{\watt} to the module. The power is mainly consumed by the two broadband \glspl{LNA} and could be significantly reduced by choosing narrow-band alternatives. With the fully packaged system measuring only \num{6}x\num{3}x\qty{4}{\centi\metre}, a measurement as in \subfigref{fig:mmtp-selection}{a} can therefore be performed without any additional laboratory infrastructure beyond the \gls{RF} source. The total cost of the used commercial components and the PCB is in the range of a few tens of euros at the time of writing, excluding the home-made magnonic chip, and potential large-volume price reductions for the components and the \glspl{PCB}.

\begin{figure}[t!]
  \centering
  \includegraphics{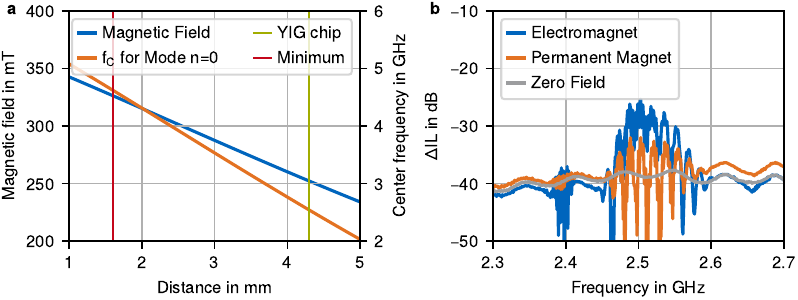}
  \caption{\textbf{Measurement with the permanent magnet of the standalone module and magnetic field and center frequency versus distance of the magnet.} \subfigcaptionref{a} compares the difference-based measurement of the \qty{500}{\micro\metre} wide \gls{SW} channel with \qty{100}{\micro\metre} propagation distance, once biased by the laboratory electromagnet and once by the integrated permanent magnet. Additionally, the zero-field measurement is included. The active magnonic chip carrier is fed by a signal generator with \qty{-15}{\dbm}. \subfigcaptionref{b} shows the analytical magnetic field and center frequency at maximum excitation efficiency for the $n=0$ mode versus the distance from the surface of the disc-shaped magnet.}
  \label{fig:mmtp-standalone}
\end{figure}

The magnetic bias is provided by a nickel-coated neodymium disc permanent magnet with a diameter of \qty{25}{\milli\metre} and a height of \qty{10}{\milli\metre}, which is placed underneath the active magnonic chip carrier and magnetizes the \gls{YIG} chip in the out-of-plane direction for the \gls{FV} configuration. The magnetic field at the chip, and with it the center frequency, is adjusted by the distance between the magnet and the chip, as seen in \subfigref{fig:mmtp-standalone}{a}. This distance is set by the 3D-printed shell that encapsulates the magnet, as well as by additional small spacers between the active magnonic chip carrier and the magnet. The minimum distance is limited to \qty{1.6}{\milli\metre} due to the thickness of the active magnonic chip carrier. With four M3 screws, the active magnonic chip carrier, magnet housing, and microcontroller board are secured together. The resulting assembly is a mechanically rigid unit without moving parts, so the bias field cannot change unintentionally during operation. This approach trades flexibility for robustness. For a module targeting a fixed operating point, however, this is sufficient, and the permanent magnetic field requires neither power nor control electronics. The target center frequency of \qty{2.5}{\giga\hertz} is reached with a spacer thickness of \qty{2.7}{\milli\metre}, corresponding to a field of about \qty{250}{\milli\tesla} at the chip. As presented in \subfigref{fig:mmtp-standalone}{a}, the highest achievable frequency is \qty{4.5}{\giga\hertz} with the utilized magnet.

\subfigref{fig:mmtp-standalone}{b} shows the difference-based measurement of the \qty{500}{\micro\metre} wide \gls{SW} channel for \qty{100}{\micro\metre} propagation distance with the integrated permanent magnet, together with the measurement using the electromagnet tuned to reach the \qty{2.5}{\giga\hertz} target frequency and a zero-field measurement using the same measurement routine. As shown, the electromagnetic coupling behaves similarly in all three measurements. The \gls{SW} passband follows the same shape in both cases, with the standalone measurement showing more insertion loss. The increase in insertion loss can be attributed to both the inhomogeneity of the permanent magnet and the potential misalignment of the magnetic field. A full quantitative analysis and advanced magnetic field design remain open for future work. Nonetheless, \subfigref{fig:mmtp-standalone}{b} proves the ability to package a magnonic module into a handheld device. The realized standalone magnonic device module marks a significant step towards practical adoption of magnonic devices, as it is the first standalone and handheld magnonic device platform to our knowledge that is capable of processing an external \gls{RF} signal and forwarding the processed signal via a serial bus interface, requiring no bulky laboratory equipment or electromagnet.

\section{Outlook}

\subsection{Power Detection}

The full-wave power detection circuit and the \gls{ADC} in this work were chosen to demonstrate the feasibility of the approach with simplicity in mind. Conceptually, the diode-based detection scheme is primarily limited by the ability to accurately detect small output voltages. To further enhance the limit and enable detection of lower input power levels, several approaches can be used. First, the input signal can be amplified before the detector, as shown in this work. Second, the power detector's output voltage can be amplified and measured more accurately. Amplification of the small \gls{DC} output signal is fundamentally feasible but requires advanced techniques, such as chopper circuitry~\cite{TI-Chopper}, to achieve the required precision. A more accurate, and likely more expensive \gls{ADC} may also yield better detection limits. Third, signal processing techniques, such as the presented difference-based measurement approach, can achieve higher accuracy. Another viable signal processing approach is lock-in amplification. In this approach, the input signal is amplitude-modulated at a low frequency, and the output signal is detected at the modulation frequency via frequency-selective detection. This mitigates noise and \gls{DC} offsets, which arise in the diode-based detector and the \gls{ADC}, but is costly, as it requires circuitry to perform the modulation and significant processing power for a digital implementation or a corresponding analog frequency-selective detection circuit. All three methodologies preserve the detector's broadband characteristic. For a signal surrounded by significant noise in the frequency spectrum, reducing the bandwidth using filters or narrow-band amplifiers can also improve the minimum detectable power.

For practical adoption, in addition to the minimum detectable power, the maximum achievable output sampling rate is a key performance indicator. The presented difference-based measurement scheme yields a maximum polling rate of about \num{4} samples per second, which is relatively low and was not optimized in this work. To improve it, future work needs to focus on selecting the \gls{ADC} and investigating the trade-off between sampling rate and minimum detectable power.

\subsection{Electromagnetic Crosstalk and Heterogeneous Integration}

In \secref{subsec:benchmarking-amcc}, it was shown that the power detector and its signal processing chain are not the limiting factor compared to the electromagnetic crosstalk. Consequently, reducing electromagnetic coupling between the transducers and the bond wires is of high importance for the application readiness of magnonic technology. The chip used to benchmark the proposed magnonic module was designed to test different geometries and was manufactured with minimal process variation at the expense of requiring long bond wires. To decrease the length and influence of the bond wires, the electromagnetic signals should be carried in a controlled geometry on the chip as close as possible to its edge. Ideally, the geometric mismatch between the waveguide on the magnonic chip and that on the bonding target should be as small as possible. This necessitates careful co-design of the chip and its surroundings. The proposed peripheral circuitry is fully CMOS-compatible and could be integrated on a single custom-designed silicon die. By using direct chip-to-chip bonding techniques without bond wires, the active magnonic chip carrier can be miniaturized to a single heterogeneous chip. This integration step, as well as the singulation of the \gls{SW} devices, can significantly reduce electromagnetic crosstalk.

\subsection{Binary Readout for Computing Applications}

Many interference-based magnonic devices~\cite{Papp-RowlandCircle,Papp-RowlandCircleSim,Greil-RowlandCircle,Papp-NeutralNetwork,Guo-Neuron,Zenbaa-ID-Gates,Mahmoud-Gates,Wang-ID,Zenbaa-ID-RF,Kozhevnikov-Holographic} only require a binary decision, which depends on the \gls{SW} amplitude at its outputs. Consequently, the quantitative analysis of the output signal of the \gls{SW} device is costly and superfluous. Such a binary threshold could be implemented in two ways, depending on whether the input signal level of the \gls{SW} device is constant or varies. For constant input signal levels, the output of the power detector can be compared with a fixed voltage reference by an analog comparator. Otherwise, a fixed attenuation structure can be used to derive a reference \gls{RF} signal level from the input signal, making the decision dependent on the \gls{SW} device's insertion loss. The difference-based scheme used in this work can be employed, but it requires switches, an \gls{ADC}, and a digital comparison, which is costly and comparably slow. The reference level could also be converted to a voltage by a second power detector and then compared to the primary detector's output voltage with an analog comparator. Both variants with the analog comparator would be significantly cheaper, more energy-efficient, faster, and simpler than the quantitative approach and thus are promising for multi-channel binary-output \gls{SW} devices.

\subsection{Platform for Magnonic Experiments}

Beyond application-oriented modules targeting higher technological readiness levels, the presented concept also serves as a platform for magnonic experiments. Compact and affordable modules ease the requirements for laboratory-grade instrumentation and make electrical \gls{SW} readout more accessible. This is especially relevant in scenarios with \gls{SW} devices with multiple inputs and outputs, but also for scientific experiments requiring parallelization due to many \gls{SW} devices to test or long-term studies of devices. The presented module implements the \gls{VISA} interface, which uses \gls{SCPI} as commonly used for controlling laboratory test and measurement equipment, allowing straightforward integration into existing measurement setups~\cite{Pico-SCPI}. The architecture can be extended to reconfigurable magnonic devices, for example with MEMS actuators~\cite{Greil-MandMEMS,Cocconcelli-MEMS-CoFeB}, currents~\cite{Zenbaa-ID-Gates,Zenbaa-ID-RF}, or piezoelectric elements~\cite{Sadovnikov-Straintronic-Coupler}, by adding the corresponding control functionality either on the active magnonic carrier or on the daughter board. Moreover, this two-part design is beneficial for space-constrained setups such as magnets or accelerators~\cite{Weigand-TimeMaxyne}, as the footprint-adaptable active magnonic chip carrier can be minimalistic while the microcontroller breakout board handles local control from a short distance.

\section{Conclusion}

This work presents a platform concept for hybrid magnonic modules, which provides the peripheral functionality a magnonic device needs to interact with conventional electronics: signal conditioning, demodulation, magnetic bias, and a digital interface. A first demonstrator, built from commercially available components, detects \glspl{SW} in the benchmark channels down to \qty{-65}{\dbm} using a diode-based power-detection circuit. The study of 25 \gls{SW} channels shows that, in this configuration, not the signal chain but electromagnetic crosstalk, dominated by the \unit{mm}-long manually bonded wires between the magnonic chip and the active magnonic chip carrier, limits the detectable signal.

The platform can be further developed in several directions. Shorter interconnects, a controlled signal geometry up to the chip edge, and device singulation are expected to reduce crosstalk. As the peripheral circuitry is CMOS-compatible, it could, in principle, be integrated with the magnonic chip into a single heterogeneous chip, thereby reducing overall size and parasitic effects. For interference-based magnonic devices~\cite{Papp-RowlandCircle,Papp-RowlandCircleSim,Greil-RowlandCircle,Papp-NeutralNetwork,Guo-Neuron,Zenbaa-ID-Gates,Mahmoud-Gates,Wang-ID,Zenbaa-ID-RF,Kozhevnikov-Holographic} that only require a binary decision, the \gls{ADC} and digital post-processing could be replaced by an analog comparator that compares the detector output to a fixed voltage or to a second power detector serving as the reference. This would make the readout even simpler, cheaper, faster, and more energy-efficient.

For laboratory experiments, the platform lowers the barrier for electrical \gls{SW} readout. Through its \gls{VISA} and \gls{SCPI} interfaces, it can be integrated into existing measurement setups and reduces the need for laboratory-grade instrumentation where it is costly or bulky, for instance, for the parallel characterization of many devices or for long-term studies. The architecture can also be extended to reconfigurable magnonic devices by adding the corresponding control functionality. Due to the low cost of custom-made \glspl{PCB}, the active magnonic chip carrier and daughter board can be easily adjusted to meet the needs of the corresponding experimental environment.

For field applications, the demonstrator's form factor enables integration of magnonic devices into larger instruments and systems, such as rack-mounted equipment or measurement devices, where the module can be connected via its USB interface. Overall, these results indicate that the modular platform is a significant step towards real-world integration of magnonic devices in conventional electronic systems.

\section*{Acknowledgements}
The authors acknowledge funding from the European Union within HORIZON-CL4-2021-DIGITAL-EMERGING-01 (No. 101070536, MandMEMS).
J.G., and M.H. gratefully acknowledge the use of the cleanroom and lab facilities at Zentrales Elektronik- \& Informationstechnologielabor (ZEIT\textsuperscript{lab}) at TUM.

\section*{Author Contributions}
\textbf{M.H.} designed, implemented, and characterized the hybrid magnonic module, including the PCB design, the power detection circuit, and the microcontroller interface. \textbf{J.G.} introduced the original conceptual idea of the hybrid magnonic module and designed and fabricated the YIG chip. All authors contributed to conceptualization, discussion of results, and manuscript review.

\section*{Competing Interests}
The authors declare no competing interests.

\section*{Data Availability Statement}
The datasets generated during and/or analyzed during this work are available from the corresponding author upon reasonable request.

% bibliography
\printbibliography

@article{Chumak-DelayLines,
	author = {Dav{\'\i}dkov\'a, Krist\'yna and Levchenko, Khrystyna O. and Serha, Rostyslav O. and Bruckner, Florian and Lindner, Morris and Dubs, Carsten and Urb\'anek, Michal and Suess, Dieter and Wang, Qi and Verba, Roman V. and Chumak, Andrii V.},
	title = {Spin-wave microscale RF delay lines for mid- and high-frequency 5G band},
	doi = {10.1063/5.0286108},
	number = {14},
	volume = {138},
	journal = {Journal of Applied Physics},
	month = oct,
	publisher = {AIP Publishing},
	year = {2025}
}

@manual{RaspberryPi-Pico2,
	date = {2024-10-15},
	title = {Raspberry Pi Pico 2 Datasheet},
	organization = {Raspberry Pi Ltd.},
	url = {https://datasheets.raspberrypi.com/pico/pico-2-datasheet.pdf},
	urldate = {2025-07-08},
	year = {2024},
	month = oct,
	day = {15}
}

@software{Pico-SCPI,
	author = {Cumps, Jan},
	title = {pico\_scpi\_usbtmc\_labtool LabVIEW compatible instrument on a Raspberry Pico},
	url = {https://github.com/jancumps/pico_scpi_usbtmc_labtool},
	license = {MIT},
	year = {2025}
}

@article{Mahmoud-SWC,
	author = {Mahmoud, Abdulqader and Ciubotaru, Florin and Vanderveken, Frederic and Chumak, Andrii V. and Hamdioui, Said and Adelmann, Christoph and Cotofana, Sorin},
	title = {Introduction to spin wave computing},
	doi = {10.1063/5.0019328},
	number = {16},
	pages = {161101},
	volume = {128},
	journal = {Journal of Applied Physics},
	month = oct,
	year = {2020}
}

@article{Connelly-TDs,
	author = {Connelly, David A. and Csaba, Gyorgy and Aquino, Hadrian Renaldo O. and Bernstein, Gary H. and Orlov, Alexei and Porod, Wolfgang and Chisum, Jonathan},
	title = {Efficient electromagnetic transducers for spin-wave devices},
	doi = {10.1038/s41598-021-97627-3},
	number = {1},
	pages = {18378},
	volume = {11},
	day = {15},
	journal = {Scientific Reports},
	month = sep,
	year = {2021}
}

@book{Thumm-HF-MST,
	author = {Thumm, Manfred and Wiesbeck, Werner and Kern, Stefan},
	publisher = {Vieweg+Teubner Verlag},
	title = {Hochfrequenzmesstechnik Verfahren und Messsysteme},
	year = {1998},
	address = {Wiesbaden},
	edition = {2., durchgesehene Auflage},
	doi = {10.1007/978-3-663-01599-4}
}

@book{Hartnagel-Fundamentals,
	author = {Hartnagel, Hans L. and Quay, R\"udiger and Rohde, Ulrich L. and Rudolph, Matthias},
	publisher = {Springer Cham},
	title = {Fundamentals of RF and Microwave Techniques and Technologies},
	year = {2023},
	doi = {10.1007/978-3-030-94100-0}
}

@article{Papp-RowlandCircle,
	author = {Papp, \'Ad\'am and Kiechle, Martina and Mendisch, Simon and Ahrens, Valentin and Sahin, Levent and Seitner, Lukas and Porod, Wolfgang and Csaba, Gy\"orgy and Becherer, Markus},
	title = {Experimental demonstration of a concave grating for spin waves in the Rowland arrangement},
	doi = {10.1038/s41598-021-93700-z},
	pages = {14239},
	volume = {11},
	journal = {Scientific Reports},
	month = jul,
	year = {2021}
}

@article{Papp-NeutralNetwork,
	author = {Papp, \'Ad\'am and Porod, Wolfgang and Csaba, Gyorgy},
	title = {Nanoscale neural network using non-linear spin-wave interference},
	doi = {10.1038/s41467-021-26711-z},
	number = {1},
	volume = {12},
	journal = {Nature Communications},
	month = nov,
	publisher = {Springer Science and Business Media LLC},
	year = {2021}
}

@article{Barman-trMOKE,
	author = {Barman, Anjan and Kimura, T. and Otani, Y. and Fukuma, Y. and Akahane, K. and Meguro, S.},
	journal = {Review of Scientific Instruments},
	title = {Benchtop time-resolved magneto-optical Kerr magnetometer},
	year = {2008},
	month = dec,
	number = {12},
	volume = {79},
	doi = {10.1063/1.3053353},
	publisher = {AIP Publishing}
}

@article{Sebastian-BLS,
	author = {Sebastian, Thomas and Schultheiss, Katrin and Obry, Bj\"orn and Hillebrands, Burkard and Schultheiss, Helmut},
	title = {Micro-focused Brillouin light scattering: imaging spin waves at the nanoscale},
	doi = {10.3389/fphy.2015.00035},
	volume = {3},
	journal = {Frontiers in Physics},
	month = jun,
	publisher = {Frontiers Media SA},
	year = {2015}
}

@article{Barman-Roadmap2021,
	author = {Barman, Anjan and Gubbiotti, Gianluca and Ladak, S and Adeyeye, A O and Krawczyk, M and Gr\"afe, J and Adelmann, C and Cotofana, S and Naeemi, A and Vasyuchka, V I and Hillebrands, B and Nikitov, S A and Yu, H and Grundler, D and Sadovnikov, A V and Grachev, A A and Sheshukova, S E and Duquesne, J-Y and Marangolo, M and Csaba, G and Porod, W and Demidov, V E and Urazhdin, S and Demokritov, S O and Albisetti, E and Petti, D and Bertacco, R and Schultheiss, H and Kruglyak, V V and Poimanov, V D and Sahoo, S and Sinha, J and Yang, H and M\"unzenberg, M and Moriyama, T and Mizukami, S and Landeros, P and Gallardo, R A and Carlotti, G and Kim, J-V and Stamps, R L and Camley, R E and Rana, B and Otani, Y and Yu, W and Yu, T and Bauer, G E W and Back, C and Uhrig, G S and Dobrovolskiy, O V and Budinska, B and Qin, H and van Dijken, S and Chumak, A V and Khitun, A and Nikonov, D E and Young, I A and Zingsem, B W and Winklhofer, M},
	title = {The 2021 Magnonics Roadmap},
	doi = {10.1088/1361-648x/abec1a},
	number = {41},
	pages = {413001},
	volume = {33},
	journal = {Journal of Physics: Condensed Matter},
	month = aug,
	publisher = {IOP Publishing},
	year = {2021}
}

@book{Reisch-HL-Bauelemente,
	author = {Reisch, Michael},
	publisher = {Springer Berlin, Heidelberg},
	title = {Halbleiter-Bauelemente},
	year = {2007},
	edition = {2. Auflage},
	series = {Springer-Lehrbuch},
	doi = {10.1007/978-3-540-73200-6}
}

@manual{TI-ADS131M02,
	date = {2021-04},
	title = {ADS131M02 2-Channel, Simultaneously-Sampling, 24-Bit, Delta-Sigma ADC},
	organization = {Texas Instruments},
	url = {https://www.ti.com/lit/ds/symlink/ads131m02.pdf},
	urldate = {2026-05-29},
	year = {2021},
	month = apr
}

@manual{Infineon-BGS12WN6,
	title = {BGS12WN6 - SPDT switch with fast switching speed},
	organization = {Infineon Technologies AG},
	year = {2026},
	url = {https://www.infineon.com/assets/row/public/documents/24/49/infineon-bgs12wn6-datasheet-en.pdf},
	urldate = {2026-05-29}
}

@manual{MiniCircuits-TSY83LN,
	date = {2025-08-06},
	title = {Low Noise Amplifier TSY-83LN+},
	organization = {Mini-Circuits},
	url = {https://www.minicircuits.com/pdfs/TSY-83LN+.pdf},
	urldate = {2026-05-29},
	year = {2025},
	month = aug,
	day = {06}
}

@manual{Infineon-BAT15,
	date = {2026},
	title = {BAT15-02EL Single silicon RF Schottky diode},
	organization = {Infineon Technologies AG},
	url = {https://www.infineon.com/assets/row/public/documents/24/49/infineon-bat15-02el-datasheet-en.pdf},
	urldate = {2026-07-10},
	year = {2026}
}

@misc{Greil-MandMEMS,
	author = {Greil, Johannes and Angotti, Antonio and Kohl, Felix and Papp, \'Ad\'am and Wagner, Matthias and Cocconcelli, Maria and Del Giacco, Andrea and Ferling, Dieter and Heinz, Bj\"orn and Maspero, Federico and Csaba, Gy\"orgy and Bertacco, Riccardo and Becherer, Markus and Pirro, Philipp},
	date = {2026},
	title = {Microscaled Tunable Magnonic RF Phase Shifters},
	doi = {10.48550/ARXIV.2606.14280},
	howpublished = {Preprint},
	copyright = {Creative Commons Attribution Non Commercial No Derivatives 4.0 International},
	publisher = {arXiv},
	year = {2026}
}

@article{Cocconcelli-MEMS-CoFeB,
	author = {Cocconcelli, M. and Maspero, F. and Micelli, A. and Toniato, A. and Del Giacco, A. and Pellizzi, N. and Plaza, A. E. and Cattoni, A. and Madami, M. and Silvani, R. and Adelmann, C. and Hamadeh, A. A. and Pirro, P. and Tacchi, S. and Ciubotaru, F. and Bertacco, R.},
	date = {2025-07},
	title = {Standalone Integrated Magnonic Devices},
	doi = {10.1002/adma.202503493},
	number = {40},
	volume = {37},
	journal = {Advanced Materials},
	publisher = {Wiley},
	year = {2025},
	month = jul
}

@misc{Greil-RowlandCircle,
	author = {Greil, Johannes and Hofschen, Maximilian and Naunheimer, Felix and Papp, \'Ad\'am and Csaba, Gy\"orgy and Becherer, Markus},
	date = {2026},
	title = {Design and Realization of Broadband Magnonic Spectrometers With Local Electrical Outputs},
	doi = {10.48550/ARXIV.2606.29995},
	howpublished = {Preprint},
	copyright = {Creative Commons Attribution Non Commercial No Derivatives 4.0 International},
	publisher = {arXiv},
	year = {2026}
}

@article{Sadovnikov-Straintronic-Coupler,
	author = {Sadovnikov, Alexandr V. and Grachev, Andrey A. and Serdobintsev, Alexey A. and Sheshukova, Svetlana Evgenevna and Yankin, Sergey S. and Nikitov, Sergey A.},
	date = {2019},
	title = {Magnon Straintronics to Control Spin-Wave Computation: Strain Reconfigurable Magnonic-Crystal Directional Coupler},
	doi = {10.1109/lmag.2019.2943117},
	pages = {1{\textendash}5},
	volume = {10},
	journal = {IEEE Magnetics Letters},
	publisher = {Institute of Electrical and Electronics Engineers (IEEE)},
	year = {2019}
}

@book{Stancil-SWs,
	author = {Stancil, Daniel and Prabhakar, Anil},
	date = {2009-01},
	title = {Spin Waves: Theory and Applications},
	doi = {10.1007/978-0-387-77865-5},
	publisher = {Springer New York},
	year = {2009},
	month = jan
}

@article{Kalinikos-Dispersion,
	author = {Kalinikos, B A and Slavin, A N},
	date = {1986-12},
	title = {Theory of dipole-exchange spin wave spectrum for ferromagnetic films with mixed exchange boundary conditions},
	doi = {10.1088/0022-3719/19/35/014},
	number = {35},
	pages = {7013{\textendash}7033},
	volume = {19},
	journal = {Journal of Physics C: Solid State Physics},
	publisher = {IOP Publishing},
	year = {1986},
	month = dec
}

@article{Kohl-SW-Interference,
	author = {Kohl, Felix and Heinz, Bj\"orn and Wagner, Matthias and Adelmann, Christoph and Ciubotaru, Florin and Pirro, Philipp},
	date = {2026-04},
	title = {Modeling interference of spin-waves and electromagnetic leakage in micron-scaled spin-wave transducers},
	doi = {10.1063/5.0308357},
	number = {16},
	volume = {128},
	journal = {Applied Physics Letters},
	publisher = {AIP Publishing},
	year = {2026},
	month = apr
}

@phdthesis{Pirro-PhD,
	author = {Philipp Pirro},
	date = {2014-07-28},
	institution = {Technischen Universit\"at Kaiserslautern},
	title = {Lineare und nichtlineare Spinwelleninteraktionen in magnetischen Mikrostrukturen},
	type = {phdthesis},
	url = {https://physik.rptu.de/fileadmin/hillebrands/Diplom-_und_Doktorarbeiten/PhD-Pirro.pdf},
	urldate = {2026-08-10},
	school = {Technischen Universit\"at Kaiserslautern},
	year = {2014},
	month = jul,
	day = {28}
}

@article{Klingler-YIGexchange,
	author = {Klingler, S and Chumak, A V and Mewes, T and Khodadadi, B and Mewes, C and Dubs, C and Surzhenko, O and Hillebrands, B and Conca, A},
	date = {2014-12},
	title = {Measurements of the exchange stiffness of YIG films using broadband ferromagnetic resonance techniques},
	doi = {10.1088/0022-3727/48/1/015001},
	number = {1},
	pages = {015001},
	volume = {48},
	journal = {Journal of Physics D: Applied Physics},
	publisher = {IOP Publishing},
	year = {2014},
	month = dec
}

@article{Greil-2ndSW,
	author = {Greil, Johannes and Golibrzuch, Matthias and Kiechle, Martina and Papp, \'Ad\'am and Ahrens, Valentin and Csaba, Gy\"orgy and Becherer, Markus},
	date = {2023-11},
	title = {Secondary Excitation of Spin Waves: How Electromagnetic Crosstalk Impacts Magnonic Devices},
	doi = {10.1109/tmag.2023.3292545},
	number = {11},
	pages = {1{\textendash}5},
	volume = {59},
	journal = {IEEE Transactions on Magnetics},
	publisher = {Institute of Electrical and Electronics Engineers (IEEE)},
	year = {2023},
	month = nov
}

@article{Kalinikos-Excitation,
	author = {Kalinikos, B. A.},
	date = {1981-08},
	title = {Spectrum and linear excitation of spin waves in ferromagnetic films},
	doi = {10.1007/bf00941342},
	number = {8},
	pages = {718{\textendash}731},
	volume = {24},
	journal = {Soviet Physics Journal},
	publisher = {Springer Science and Business Media LLC},
	year = {1981},
	month = aug
}

@article{Vlaminck-FV-IndModel,
	author = {Vlaminck, V. and Bailleul, M.},
	date = {2010-01},
	title = {Spin-wave transduction at the submicrometer scale: Experiment and modeling},
	doi = {10.1103/physrevb.81.014425},
	number = {1},
	pages = {014425},
	volume = {81},
	journal = {Physical Review B},
	publisher = {American Physical Society (APS)},
	year = {2010},
	month = jan
}

@article{Lucassen-Meander-AESWS,
	author = {Lucassen, Juriaan and Schippers, Casper F. and Rutten, Luuk and Duine, Rembert A. and Swagten, Henk J. M. and Koopmans, Bert and Lavrijsen, Reinoud},
	date = {2019-07},
	title = {Optimizing propagating spin wave spectroscopy},
	doi = {10.1063/1.5090892},
	number = {1},
	volume = {115},
	journal = {Applied Physics Letters},
	publisher = {AIP Publishing},
	year = {2019},
	month = jul
}

@article{Sushruth-FV-AESWS,
	author = {Sushruth, M. and Grassi, M. and Ait-Oukaci, K. and Stoeffler, D. and Henry, Y. and Lacour, D. and Hehn, M. and Bhaskar, U. and Bailleul, M. and Devolder, T. and Adam, J.-P.},
	date = {2020-11},
	title = {Electrical spectroscopy of forward volume spin waves in perpendicularly magnetized materials},
	doi = {10.1103/physrevresearch.2.043203},
	number = {4},
	pages = {043203},
	volume = {2},
	journal = {Physical Review Research},
	publisher = {American Physical Society (APS)},
	year = {2020},
	month = nov
}

@article{Flebus-RM2024,
	author = {Flebus, Benedetta and Grundler, Dirk and Rana, Bivas and Otani, YoshiChika and Barsukov, Igor and Barman, Anjan and Gubbiotti, Gianluca and Landeros, Pedro and Akerman, Johan and Ebels, Ursula and Pirro, Philipp and Demidov, Vladislav E and Schultheiss, Katrin and Csaba, Gyorgy and Wang, Qi and Ciubotaru, Florin and Nikonov, Dmitri E and Che, Ping and Hertel, Riccardo and Ono, Teruo and Afanasiev, Dmytro and Mentink, Johan and Rasing, Theo and Hillebrands, Burkard and Kusminskiy, Silvia Viola and Zhang, Wei and Du, Chunhui Rita and Finco, Aurore and van der Sar, Toeno and Luo, Yunqiu Kelly and Shiota, Yoichi and Sklenar, Joseph and Yu, Tao and Rao, Jinwei},
	date = {2024-06},
	title = {The 2024 magnonics roadmap},
	doi = {10.1088/1361-648x/ad399c},
	number = {36},
	pages = {363501},
	volume = {36},
	journal = {Journal of Physics: Condensed Matter},
	publisher = {IOP Publishing},
	year = {2024},
	month = jun
}

@article{Gubbiotti-RM3D,
	author = {Gubbiotti, Gianluca and Barman, Anjan and Ladak, Sam and Bran, Cristina and Grundler, Dirk and Huth, Michael and Plank, Harald and Schmidt, Georg and van Dijken, Sebastiaan and Streubel, Robert and Dobrovoloskiy, Oleksandr and Scagnoli, Valerio and Heyderman, Laura and Donnelly, Claire and Hellwig, Olav and Fallarino, Lorenzo and Jungfleisch, M Benjamin and Farhan, Alan and Maccaferri, Nicol\`o and Vavassori, Paolo and Fischer, Peter and Tomasello, Riccardo and Finocchio, Giovanni and Cl\'erac, Rodolphe and Sessoli, Roberta and Makarov, Denys and Sheka, Denis D and Krawczyk, Maciej and Gallardo, Rodolfo and Landeros, Pedro and d{\textquoteright}Aquino, Massimiliano and Hertel, Riccardo and Pirro, Philipp and Ciubotaru, Florin and Becherer, Markus and Gartside, Jack and Ono, Teruo and Bortolotti, Paolo and Fern\'andez-Pacheco, Amalio},
	date = {2025-02},
	title = {2025 roadmap on 3D nanomagnetism},
	doi = {10.1088/1361-648x/ad9655},
	number = {14},
	pages = {143502},
	volume = {37},
	journal = {Journal of Physics: Condensed Matter},
	publisher = {IOP Publishing},
	year = {2025},
	month = feb
}

@misc{Guo-Neuron,
	author = {Guo, Mengying and Jing, Xudong and Davidkova, Krist\'yna and Verba, Roman and Zhou, Zhenyu and Guo, Xueyu and Dubs, Carsten and Gao, Chuan and Rao, Yiheng and Cai, Kaiming and Li, Jing and Pirro, Philipp and Chumak, Andrii V. and Wang, Qi},
	date = {2026},
	title = {Integrated magnonic neural circuits based on nonlinear wave neurons},
	doi = {10.48550/ARXIV.2606.11703},
	howpublished = {Preprint},
	copyright = {Creative Commons Attribution 4.0 International},
	publisher = {arXiv},
	year = {2026}
}

@techreport{TI-Chopper,
	author = {Art Kay and Marek Lis},
	institution = {Texas Instruments},
	title = {Optimizing Chopper Amplifier Accuracy},
	note = {Revised version; originally published February 2024},
	number = {SBOA586A},
	type = {Technical White Paper},
	url = {https://www.ti.com/lit/pdf/sboa586},
	urldate = {2026-10-23},
	month = may,
	year = {2025}
}

@article{Papp-RowlandCircleSim,
	author = {Papp, \'Ad\'am and Porod, Wolfgang and Csurgay, \'Arp\'ad I. and Csaba, Gy\"orgy},
	date = {2017-08},
	title = {Nanoscale spectrum analyzer based on spin-wave interference},
	doi = {10.1038/s41598-017-09485-7},
	number = {1},
	volume = {7},
	journal = {Scientific Reports},
	publisher = {Springer Science and Business Media LLC},
	year = {2017},
	month = aug
}

@article{Zenbaa-ID-Gates,
	author = {Zenbaa, Noura and Majcen, Fabian and Abert, Claas and Bruckner, Florian and Mauser, Norbert J. and Schrefl, Thomas and Wang, Qi and Suess, Dieter and Chumak, Andrii V.},
	date = {2025-05},
	title = {Realization of inverse-design magnonic logic gates},
	doi = {10.1126/sciadv.adu9032},
	number = {21},
	volume = {11},
	journal = {Science Advances},
	publisher = {American Association for the Advancement of Science (AAAS)},
	year = {2025},
	month = may
}

@inproceedings{Mahmoud-Gates,
	author = {Mahmoud, Abdulqader and Vanderveken, Frederic and Adelmann, Christoph and Ciubotaru, Florin and Hamdioui, Said and Cotofana, Sorin},
	date = {2020-10},
	title = {4-output Programmable Spin Wave Logic Gate},
	doi = {10.1109/iccd50377.2020.00062},
	pages = {332{\textendash}335},
	publisher = {IEEE},
	year = {2020},
	month = oct,
	book = {2020 IEEE 38th International Conference on Computer Design (ICCD)}
}

@inproceedings{Mahmoud-FullAdder,
	author = {Mahmoud, Abdulqader and Vanderveken, Frederic and Ciubotaru, Florin and Adelmann, Christoph and Cotofana, Sorin and Hamdioui, Said},
	date = {2021-05},
	title = {Spin Wave Based Full Adder},
	doi = {10.1109/iscas51556.2021.9401524},
	pages = {1{\textendash}5},
	publisher = {IEEE},
	year = {2021},
	month = may,
	book = {2021 IEEE International Symposium on Circuits and Systems (ISCAS)}
}

@article{Wang-ID,
	author = {Wang, Qi and Chumak, Andrii V. and Pirro, Philipp},
	date = {2021-05},
	title = {Inverse-design magnonic devices},
	doi = {10.1038/s41467-021-22897-4},
	number = {1},
	volume = {12},
	journal = {Nature Communications},
	publisher = {Springer Science and Business Media LLC},
	year = {2021},
	month = may
}

@article{Zenbaa-ID-RF,
	author = {Zenbaa, Noura and Abert, Claas and Majcen, Fabian and Kerber, Michael and Serha, Rostyslav O. and Knauer, Sebastian and Wang, Qi and Schrefl, Thomas and Suess, Dieter and Chumak, Andrii V.},
	date = {2025-01},
	title = {A universal inverse-design magnonic device},
	doi = {10.1038/s41928-024-01333-7},
	journal = {Nature Electronics},
	publisher = {Springer Science and Business Media LLC},
	year = {2025},
	month = jan
}

@article{Kozhevnikov-Holographic,
	author = {Kozhevnikov, A. and Gertz, F. and Dudko, G. and Filimonov, Y. and Khitun, A.},
	date = {2015-04},
	title = {Pattern recognition with magnonic holographic memory device},
	doi = {10.1063/1.4917507},
	number = {14},
	volume = {106},
	journal = {Applied Physics Letters},
	publisher = {AIP Publishing},
	year = {2015},
	month = apr
}

@article{Connelly-GGG,
	author = {Connelly, David A. and Aquino, Hadrian Renaldo O. and Robbins, Maxwell and Bernstein, Gary H. and Orlov, Alexei and Porod, Wolfgang and Chisum, Jonathan},
	date = {2021},
	title = {Complex Permittivity of Gadolinium Gallium Garnet From 8.2 to 12.4 GHz},
	doi = {10.1109/lmag.2021.3132850},
	pages = {1{\textendash}4},
	volume = {12},
	publisher = {Institute of Electrical and Electronics Engineers (IEEE)},
	year = {2021},
	journal = {IEEE Magnetics Letters}
}

@article{Weigand-TimeMaxyne,
	author = {Weigand, Markus and Wintz, Sebastian and Gr\"afe, Joachim and Noske, Matthias and Stoll, Hermann and Van Waeyenberge, Bartel and Sch\"utz, Gisela},
	date = {2022-07},
	title = {TimeMaxyne: A Shot-Noise Limited, Time-Resolved Pump-and-Probe Acquisition System Capable of 50 GHz Frequencies for Synchrotron-Based X-ray Microscopy},
	doi = {10.3390/cryst12081029},
	number = {8},
	pages = {1029},
	volume = {12},
	publisher = {MDPI AG},
	year = {2022},
	month = jul,
	journal = {Crystals}
}

@software{scikit-rf,
	author = {Arsenovic, Alexander and Hillairet, Julien and Anderson, Jackson and Forst\'en, Henrik and Rie{\ss}, Vincent and Eller, Michael and Sauber, Noah and Weikle, Robert and Barnhart, William and Forstmayr, Franz},
	title = {scikit-rf: An Open Source Python Package for Microwave Network Creation, Analysis, and Calibration [Speaker's Corner]},
	doi = {10.1109/MMM.2021.3117139},
	journal = {IEEE Microwave Magazine},
	number = {1},
	pages = {98-105},
	volume = {23},
	year = {2022}
}

\newpage

\appendix

\section{Analytical Modeling of the Transmission Characteristics of the YIG Benchmark Chip}
\label{sec:appendix-analytical-sw}

The transmission characteristics $\left|S_{21}\right|$ of the \gls{YIG} benchmark chip can be predicted analytically with the help of the excitation efficiency of the \gls{SW} transducers and the \gls{SW} dispersion relation. First, the excitation efficiency of the transducers is calculated, and then it is combined with the dispersion relation to predict the transmission characteristics of the \gls{SW} channels on the \gls{YIG} benchmark chip.

\subsection{Excitation Efficiency of the Spin-Wave Transducers}

\begin{figure}[ht!]
 \centering
 \includegraphics{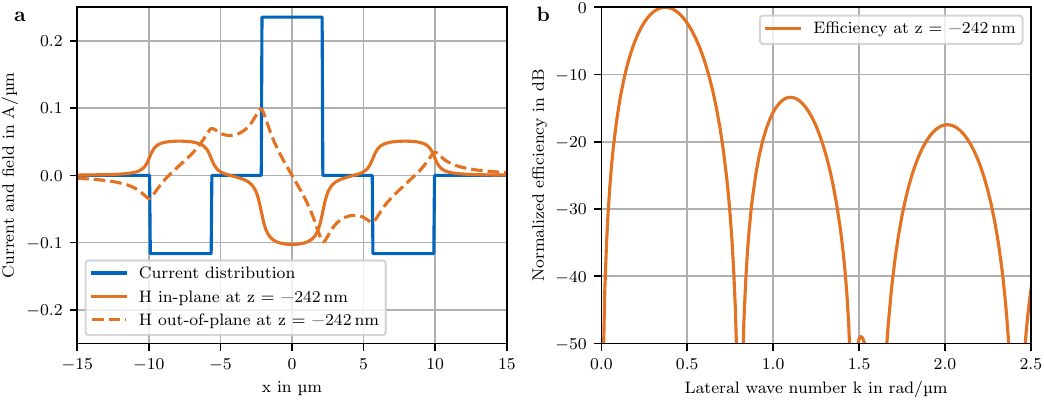}
 \caption{\textbf{Excitation efficiency of the utilized \gls{CPW} transducers.} \subfigcaptionref{a} shows the current distribution in the \gls{CPW} transducer and the corresponding magnetic field strength in the middle of the \qty{485}{\nano\metre} thick \gls{YIG} film under the assumption of a uniformly distributed current of \qty{1}{\ampere} in the signal conductor of the \gls{CPW}. For the excitation efficiency, the in-plane component is utilized. \subfigcaptionref{b} shows the power-related excitation efficiency of the utilized transducers, which is derived by squaring the amplitude-related excitation efficiency.}
 \label{fig:mdk-transducer}
\end{figure}

In this work, only \gls{CPW} transducers with identical geometry are utilized. The traces are measured after fabrication using an optical microscope. The signal and ground traces measure \qty{4.3}{\micro\metre} with \qty{3.5}{\micro\metre} gap between the traces. The measured aluminum metallization thickness is \qty{250}{\nano\metre}. The amplitude-related excitation efficiency of the transducers can be calculated by applying the Fourier transform to the spatial in-plane magnetic field strength, which is derived through the analytical solution of the Biot-Savart law for a uniformly distributed current in the \gls{CPW} traces~\cite{Kalinikos-Excitation,Lucassen-Meander-AESWS,Sushruth-FV-AESWS,Pirro-PhD,Greil-RowlandCircle}. The power-related excitation efficiency is derived by squaring the amplitude-related excitation efficiency and shown in \subfigref{fig:mdk-transducer}{b}. \subfigref{fig:mdk-transducer}{a} depicts the utilized current distribution in the \gls{CPW} transducer and the corresponding magnetic field strength in the middle of the \qty{485}{\nano\metre} \gls{YIG} film.

\subsection{Spin-Wave Dispersion Relation}

The Slavin-Kalinikos dispersion relation~\cite{Kalinikos-Dispersion} can be simplified for the forward-volume configuration, which yields

\begin{equation}
 \omega_n = \gamma \mu_0 \sqrt{\left[H_\_{0} + D_\_{ex} k_\_{tot}^2\right] \left[H_\_{0} + D_\_{ex} k_\_{tot}^2 + M_\_{S} \frac{k^2}{k_\_{tot}^2} \left(1 - \frac{k^2}{k_\_{tot}^2} \frac{2}{1+\delta_{n0}} \frac{1-\left(-1\right)^n\_{e}^{-kd}}{kd}\right) \right]} 
 \label{eq:dispersion-relation}
\end{equation}

with the internal magnetic bias field $H_\_{0} = \mu_0 H_\_{ext} - M_\_{eff}$, the exchange constant $D_\_{ex} = 2A_\_{ex}/M_\_{S}$, and the saturation magnetization $M_\_{S}$. The $n$ refers to the mode number in the thickness of the \gls{YIG} film, which yields the wave vector $k_z$ in the out-of-plane direction. The total wave vector $k_\_{tot} = \sqrt{k^2 + k_\_{z}^2}$ is therefore composed of the lateral wave number $k$ and the standing wave number in the thickness $k_\_{z} = \frac{n\pi}{d}$ under the common assumption of fully unpinned surface spins. This separation is required because the lateral wavenumber mainly determines the dipolar exchange energy; thus, the spectra differ significantly for different mode numbers. $\delta_{n0}$ is the Kronecker delta, which is 1 if $n=0$ and 0 otherwise. For the \qty{485}{\nano\metre} thick \gls{YIG} film, it is assumed that the saturation magnetization $M_\_{S}$ is equal to the effective magnetization $M_\_{eff}$, which is determined to be \qty{134}{\kilo\ampere\per\metre} through ferromagnetic resonance measurements. The exchange constant $A_\_{ex}$ is assumed to be \qty{3.7e-12}{\joule\per\metre}~\cite{Klingler-YIGexchange}. Thus, all parameters except the external magnetic bias field $H_\_{ext}$ are known for a certain \gls{SW} mode number $n$.

\begin{figure}[ht!]
  \centering
  \includegraphics{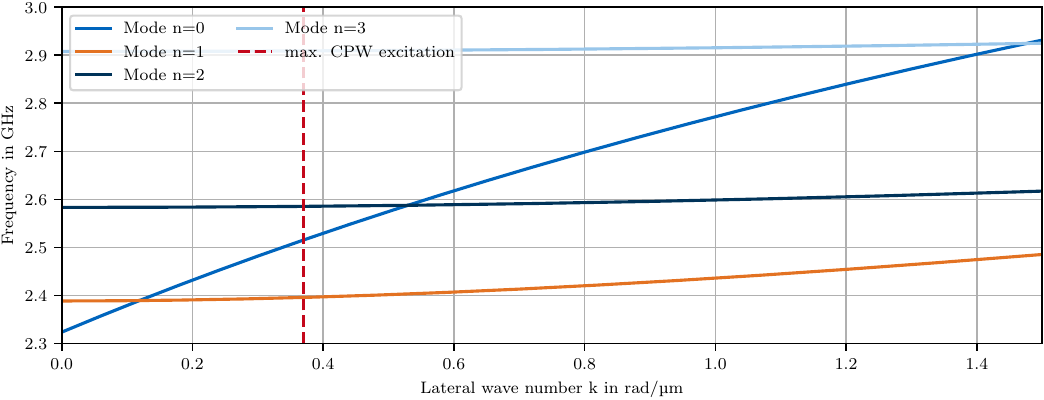}
  \caption{\textbf{Analytical dispersion relation of the forward-volume configuration in the \qty{485}{\nano\metre} thick \gls{YIG} film.} The dispersion relation is calculated for the first three mode numbers $n$ in the thickness direction of the \gls{YIG} film. The out-of-plane magnetic bias field is set to \qty{251.3}{\milli\tesla}.}
  \label{fig:mdk-dispersion}
\end{figure}

\figref{fig:mdk-dispersion} depicts the analytical dispersion relation of the first four thickness modes in the \qty{485}{\nano\metre} thick \gls{YIG} film for an out-of-plane magnetic bias field of \qty{251.3}{\milli\tesla}, which is the best fit for the conducted experiments with center frequency \qty{2.5}{\giga\hertz}. In the simplified analytical study, both mode-to-mode coupling and avoided crossings between modes are neglected. This approximates the individual modes as independent superposed transmission channels. The excitation efficiency of the \gls{SW} modes with the transducers is related to the lateral wave number $k$ and the mode mismatch between the excitation field and the \gls{SW} mode over the thickness. In this work, all measurements are conducted using a single-tone excitation in the frequency domain. Consequently, for instance, at \qty{2.4}{\giga\hertz} both modes $n=0$ and $n=1$ will be excited, yielding a superposed propagation of two \glspl{SW} with different lateral wavelengths. \figref{fig:mdk-dispersion} includes the excitation maximum of the utilized \gls{CPW} transducer. Thus, when measuring the \gls{SW} spectrum over frequency, the excitation maximum of $n=1$ precedes the maximum of $n=0$ in the frequency domain. The gentler slope of $n=1$ compared to $n=0$ significantly squeezes the excitation spectrum, yielding a narrower peak in frequency space. Consequently, the multi-mode propagation of \glspl{SW} can not be neglected for the conducted experiments.

\subsection{Analytical Transmission Characteristics of the Spin-Wave Channels}

With the help of the approximation that the \glspl{SW} modes do not interact with each other, the \gls{SW} spectrum can be approximated by summing the different propagation modes. As the focus of this work is not to fully model \gls{SW} spectra, the relative mode mismatch is not calculated and instead approximated to fit the measured \gls{SW} spectra. The transmission characteristic $S_{21,\_{norm}}$ is only calculated without \gls{SW} damping and with respect to its maximum. The characteristic is offset afterward to match the measured insertion loss. This yields

\begin{equation}
 S_{21,\_{norm}}(f) = \sum_n m_n \eta_\_{exc}(k_n(f)) \_{e}^{j k_n(f) D} \eta_\_{exc}(k_n(f))
\end{equation}

in accordance with Vlaminck and Bailleul~\cite{Vlaminck-FV-IndModel}. Here $m_n$ is the mode mismatch constant, $\eta_\_{exc}$ relates to the complex amplitude-related excitation efficiency, and $D$ to the propagation distance in the channel to model the interference of the different modes at the detection transducer. The resulting normalized transmission scattering parameter $S_{21,\_{norm}}$ is by definition amplitude-related as well.

\begin{figure}
 \centering
 \includegraphics{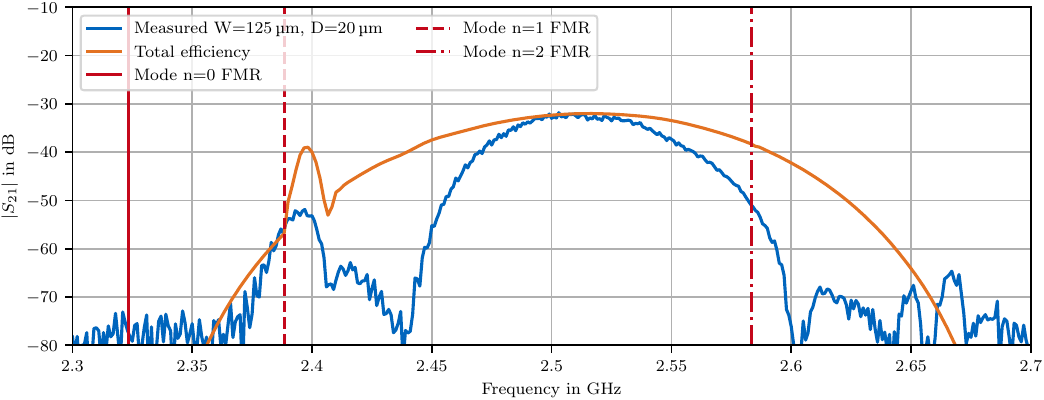}
 \caption{\textbf{Comparison of the measured transmission characteristic and the analytical model.} The analytical multi-mode propagation model is calculated for a \qty{485}{\nano\metre} thick \gls{YIG} film with mismatch constants $m_0=1$, $m_1=0.4$, $m_2=0.01$ and constant offset \qty{-32}{\decibel}. The propagation distance is set to \qty{20}{\micro\metre}, which corresponds to the shown measured \qty{125}{\micro\metre} wide and \qty{20}{\micro\metre} long \gls{SW} channel on the \gls{YIG} benchmark device.}
 \label{fig:mdk-mmp}
\end{figure}

In \figref{fig:mdk-mmp}, the analytical model is compared with the measured transmission characteristic of the \qty{125}{\micro\metre} wide and \qty{20}{\micro\metre} long \gls{SW} channel on the \gls{YIG} benchmark device. For the measurement, the field was varied around \qty{250}{\milli\tesla} to reach a center frequency of \qty{2.5}{\giga\hertz}. The analytical model here uses as before a field of \qty{251.3}{\milli\tesla} with the measured \gls{CPW} dimensions of \qty{4.3}{\micro\metre} wide conductors with \qty{3.5}{\micro\metre} gap. The insertion loss is matched by applying a fixed offset of \qty{-32}{\decibel} to the model. Similarly, the mismatch-matching constants $m_0=1$, $m_1=0.4$, and $m_2=0.01$ are chosen to fit the measured data. Notably, the model lacks accuracy in the absolute value for the first peak and the stop-band thereafter. Also, the passband for the $n=0$ peak is wider than measured, possibly due to the avoided crossing between $n=0$ and $n=2$, which is not accounted for in the simplified analytical model. Overall, the simplified model can still describe the main features of the transmission characteristic and is therefore sufficient for this work. Further accuracy is likely to be achieved by analytically accounting for mode-to-mode interactions, improving magnetic excitation field calculations, and considering avoided crossings.

\newpage

\section{VNA and Active Magnonic Chip Carrier Measurements of the YIG Benchmark Chip}
\label{sec:appendix-all-channels}

\begin{figure}[ht!]
  \centering
  \includegraphics{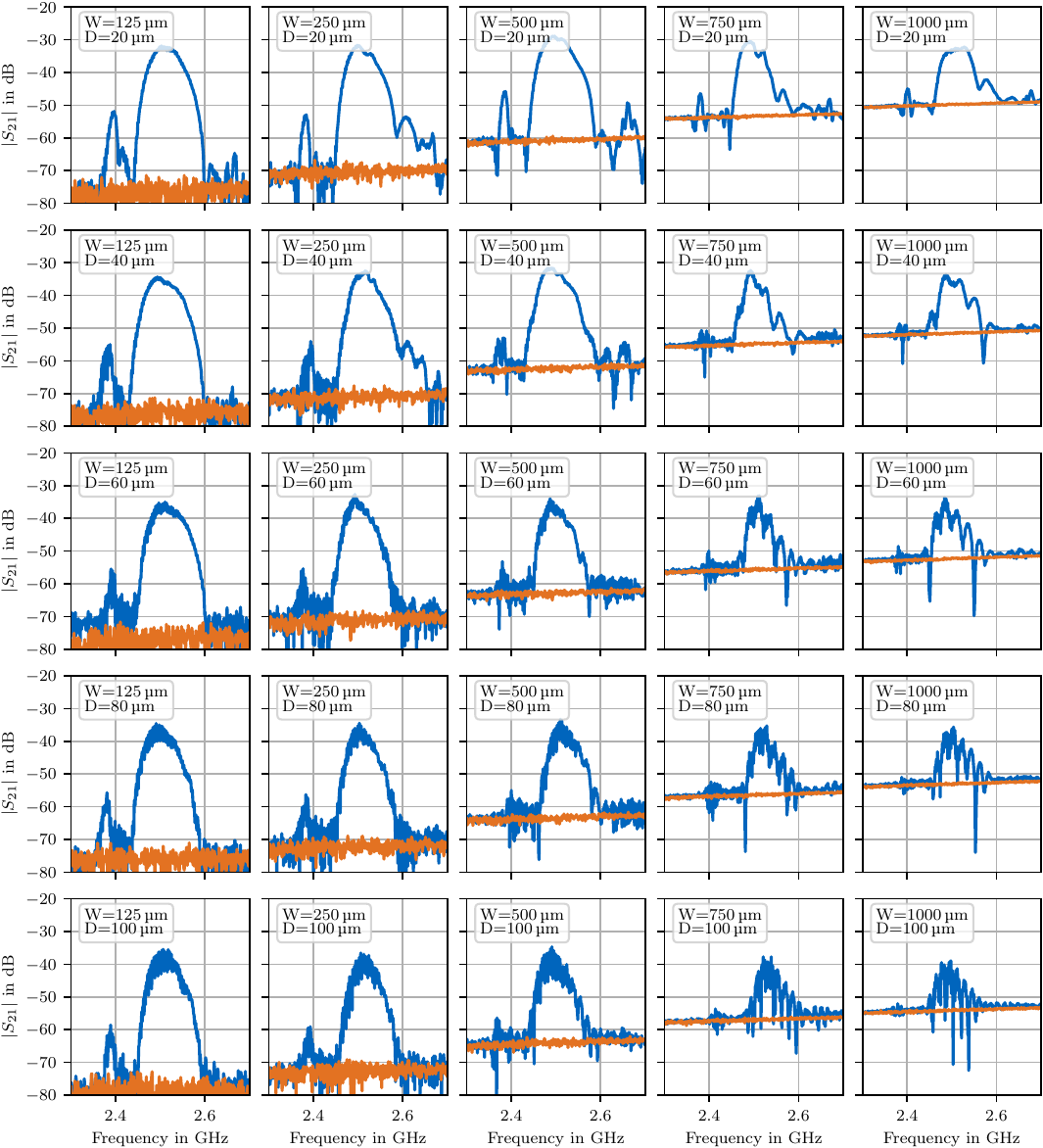}
  \caption{\textbf{Transmission characteristics of all \gls{SW} channels on the YIG chip measured with a calibrated VNA using \qty{150}{\micro\metre} ground-signal-ground probes.} The measurements shown in blue are raw $S_{21}$ parameters, with the out-of-plane magnetic field tuned around \qty{250}{\milli\tesla} to reach the target center frequency of \qty{2.5}{\giga\hertz} in forward volume configuration. The zero-field measurements are included as orange lines. The channels were excited with \qty{-15}{\dbm} input power at the input CPW.}
  \label{fig:vna-all}
\end{figure}

\newpage

\begin{figure}[ht!]
  \centering
  \includegraphics{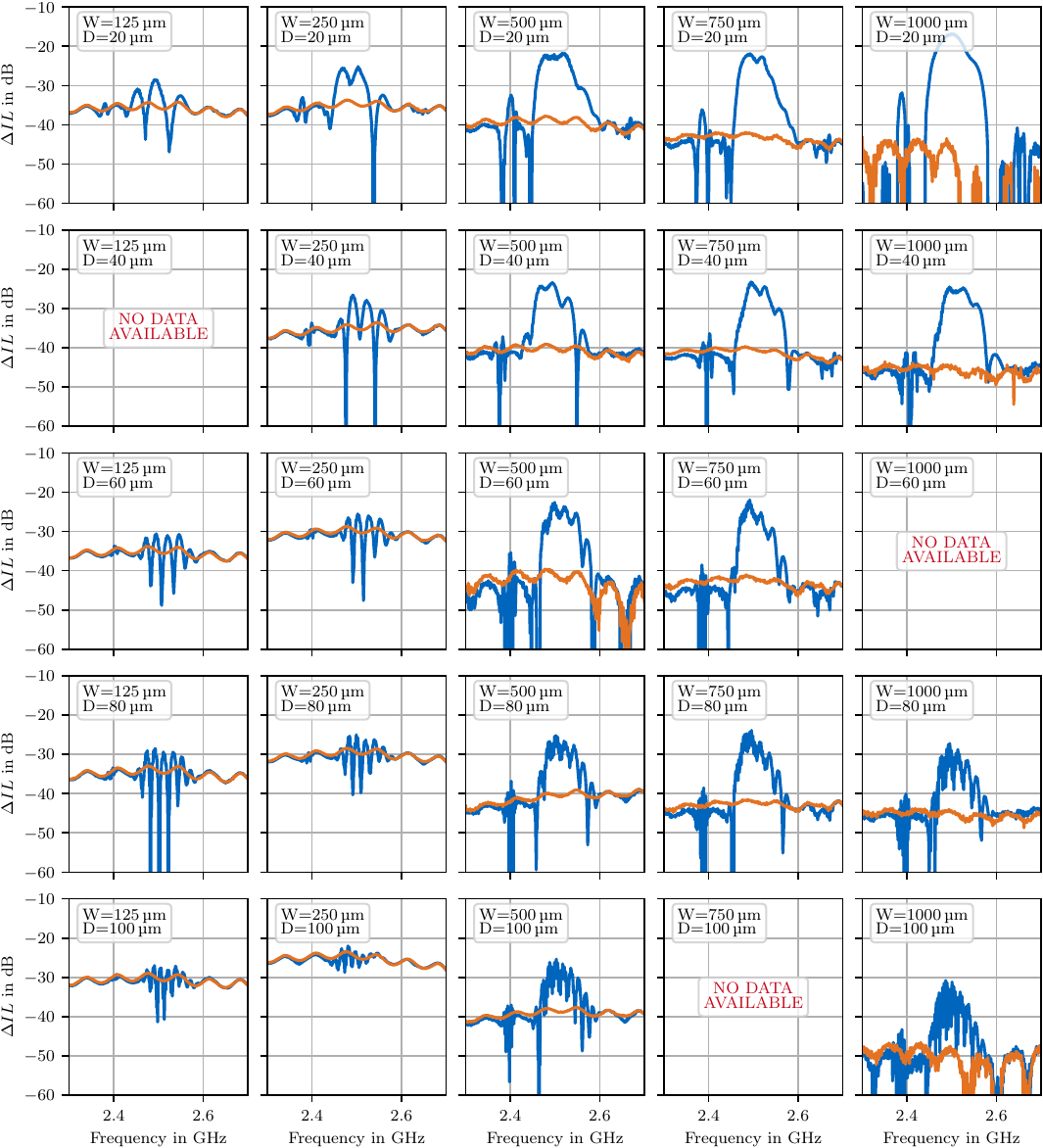}
  \caption{\textbf{Measured insertion loss difference between the reference channels and the \gls{SW} channels.} The plot shows the result for all measured 22 \gls{SW} channels on the YIG Chip with the difference-based measurement scheme using the active magnonic chip carrier. All measurements were performed with the active magnonic chip carrier under an external magnetic bias field of about \qty{250}{\milli\tesla} to achieve the target center frequency of \qty{2.5}{\giga\hertz} in the forward-volume configuration. The zero-field measurements are included as orange lines, with the \gls{SW} measurements shown in blue. The output power of the signal generator is set to \qty{-15}{\dbm}. Three channels are not shown due to unsuccessful bonding.}
  \label{fig:mmtp-all}
\end{figure}

\newpage

\section{Electromagnetic Crosstalk Analysis of YIG Benchmark Chip}
\label{sec:vna-crosstalk}

\begin{figure}[ht!]
  \centering
  \includegraphics{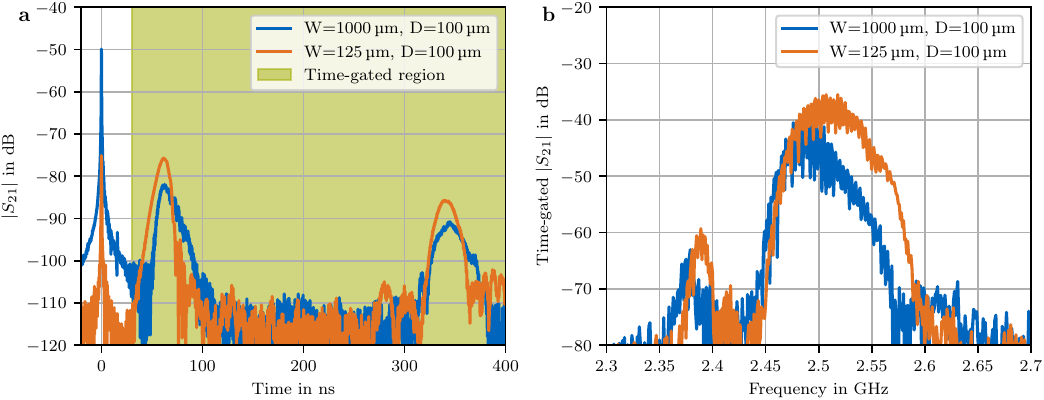}
  \caption{\textbf{Time-Domain Transmission Signals and Time-Gated $S_{21}$ Measurements.} In \subfigcaptionref{a}, the transmission measurement of the SW channels with \qty{20}{\micro\metre} propagation distance and channel widths of \qty{125}{\micro\metre}, and \qty{1000}{\micro\metre} measured with a calibrated VNA using \qty{150}{\micro\metre} ground-signal-ground probes in the time-domain are shown. \subfigcaptionref{b} shows the extracted SW signal by time-domain gating the measured $S_{21}$ parameters. These are free of electromagnetic crosstalk due to the removal of components between \qty{-30}{\nano\second} and \qty{30}{\nano\second} in the time domain. The out-of-plane magnetic field is tuned around \qty{250}{\milli\tesla} to reach the target center frequency of \qty{2.5}{\giga\hertz} in forward volume configuration.}
  \label{fig:vna-tdr}
\end{figure}

\subfigref{fig:vna-tdr}{a} shows three peaks at \qty{0}{\nano\second}, \qty{60}{\nano\second} and \qty{345}{\nano\second} in the time domain for both \gls{SW} channels. Fundamentally, \glspl{SW} have a lower group velocity than the electromagnetic crosstalk signal, which propagates with a group velocity close to the speed of light. Thus, the two signals can be separated in the time domain. The peak at \qty{0}{\nano\second} is the electromagnetic crosstalk between the input and output transducers, which is present in both \gls{SW} channels at different levels. The difference in levels in the time domain in \subfigref{fig:vna-tdr}{a} directly corresponds to the different levels of electromagnetic crosstalk seen in the \gls{VNA} measurements shown in \figref{fig:vna-all}. With the help of the dispersion relation, the quickest possible propagation time of the \glspl{SW} in the present \gls{FV} configuration with \qty{100}{\micro\metre} propagation distance can be estimated to be \qty{30}{\nano\second}. The large peak at \qty{60}{\nano\second} corresponds to the thickness mode $n=0$, while the $n=1$ mode propagates significantly slower and yields the peak at \qty{345}{\nano\second}. The \gls{SW} signal of both channels also differs. This is likely a result of the differing transducer lengths, and the fact that the measurement with $W=\qty{1000}{\micro\metre}$ is almost completely crosstalk-dominated, as seen in \figref{fig:vna-all}, and thus degraded in quality.

The time-domain gating with the time threshold \qty{30}{\nano\second} removes the electromagnetic crosstalk and allows for a clear observation of the \gls{SW} signal for both channels, as shown in \subfigref{fig:vna-tdr}{b}. Thus, it is clear that the ripples and the higher base level on the \qty{1000}{\micro\metre} channel are due to electromagnetic crosstalk between the input and output transducers, which is more pronounced with longer transducers. Time-domain gating was performed using the scikit-rf library~\cite{scikit-rf}.

While the procedure allows \gls{SW} signal recovery of the measured \gls{VNA} data, it cannot be applied to data measured with the active magnonic chip carrier, as the power detection circuit inherently cannot perform phase-sensitive measurements. However, knowledge of the electromagnetic coupling-dominated transmission characteristics can be applied to data measured with the active magnonic chip carrier. As seen in \figref{fig:mmtp-all}, most channels feature strong electromagnetic coupling at similar levels as the \gls{SW} passband. This consequently causes the strong ripples observed in the \gls{SW} passbands and prevents clean \gls{SW} transmission spectra, as seen in the \gls{VNA} measurements.

\newpage

\section{Analytical Analysis of the Power Detection Circuit}
\label{sec:pd-analytical}

\subsection{Analytical Derivation of the Output Voltage}
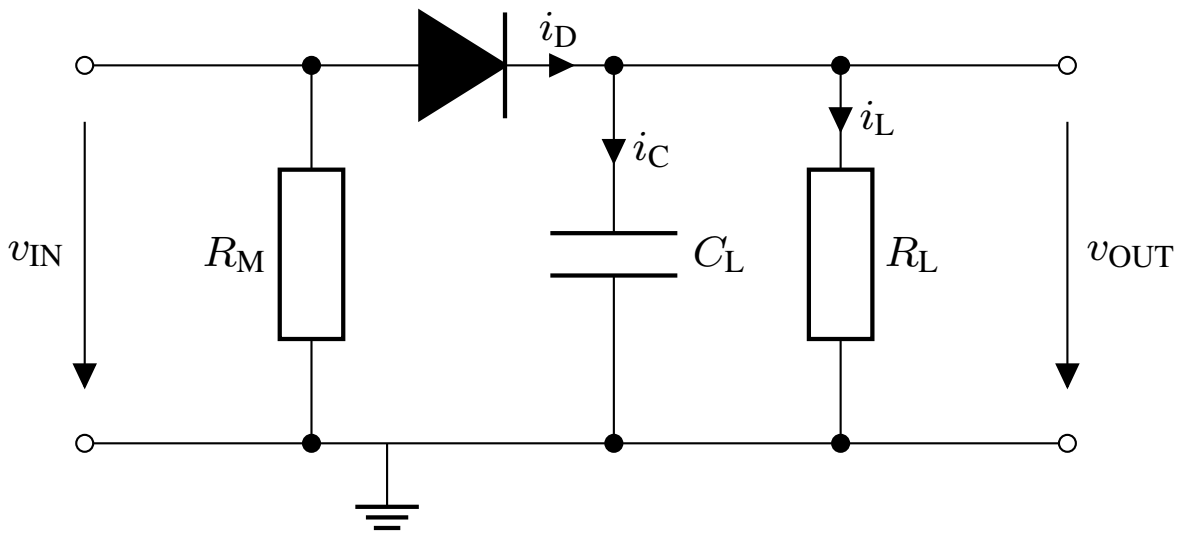
\begin{figure}[ht!]
  \centering
  \begin{circuitikz}[european, straight voltages]
    \draw (0,2.5) to [open,v=$v_\_{IN}$,o-o] +(0,-2.5)
 ++(0,0) -- ++(1.5,0) to[R,l_=$R_\_{M}$,*-*] +(0,-2.5) -- +(-1.5,-2.5)
 ++(0,0) to[full diode,i=$i_\_{D}$] ++(2,0) to[C,l=$C_\_{L}$,i>^=$i_\_{C}$] +(0,-2.5) -- +(-2,-2.5)
 ++(0,0) to[short,*-] ++(1.5,0) to[R,l=$R_\_{L}$,i>^=$i_\_{L}$] +(0,-2.5) to[short,-*] +(-1.5,-2.5)
 ++(0,0) to[short,*-] ++(1.5,0) to[open,v^=$v_\_{OUT}$,o-o] +(0,-2.5) to[short,-*] +(-1.5,-2.5);
    \draw (2,0) node[ground]{};
  \end{circuitikz}
  \caption{\textbf{Half-wave diode-based power detection circuit} as proposed by \cite{Thumm-HF-MST} and~\cite{Infineon-BAT15}. The power detector is fed by $v_\_{IN}$ on the left. The output voltage $v_\_{OUT}$ is proportional to the charge accumulated on the load capacitance $C_\_{L}$ through the diode. $R_\_{M}$ matches the input impedance of the detector circuit, and $R_\_{L}$ ensures a constant load on the output.}
  \label{fig:pd-base-circuit}
\end{figure}

First, the analytical derivation of the output voltage of a half-wave diode-based power detection circuit is presented, as shown in \figref{fig:pd-base-circuit}. The BAT15-02EL Schottky diode offered by Infineon~\cite{Infineon-BAT15} was utilized for this work. Schottky diodes are preferred for power detection because their \textquote{current conduction mechanism remains inertialess up to frequencies of 1000 GHz}~\cite{Hartnagel-Fundamentals}. Therefore, Schottky diodes have small parasitic reactance~\cite{Thumm-HF-MST}. The diode is modeled solely with its \gls{DC} characteristic in the following. The Shockley model

\begin{equation}
 i_\_{D} = I_\_{S} \left( \_{e}^{\frac{v_\_{D}-i_\_{D}R_\_{S}}{NV_\_{T}}}-1 \right)
\label{eq:diode-Shockley}
\end{equation}

models the diode's behavior utilizing the reverse saturation current $I_\_{S}$, temperature voltage $V_\_{T}=k_\_{B}T/e$ ($\approx\qty{25.9}{\milli\volt}$ at room temperature), emission coefficient $N$ and series resistance $R_\_{S}$. For the selected Schottky diode, the parameters of the Shockley model ($I_\_{S}=\qty{131}{\nano\ampere}$, $N=1.09$ and $R_\_{S}=\qty{4.85}{\ohm}$) were acquired by fitting the Shockley model to the measured \gls{DC} characteristic of the diode. For the analysis, a continuous wave excitation of

\begin{equation}
 v_\_{IN} = A_\_{IN}\sin\left(\omega_\_{C} t\right)
\label{eq:pd-input-voltage} 
\end{equation}

with amplitude $A_\_{IN}$ and angular frequency $\omega_\_{C}$ is assumed. As the following analysis targets input powers smaller than \qty{-20}{\dbm}, which corresponds to $A_\_{IN} \le \qty{31.6}{\milli\volt}$, the effect of the small $R_\_{S}$ can be neglected, as the differential resistance of the diode is significantly larger. Kirchhoff's current law on the output node (see \figref{fig:pd-base-circuit}) in combination with the Shockley model \eqref{eq:diode-Shockley} and the commonly known equations for capacitance and resistance yields 

\begin{equation}
 I_\_{S} \left( \_{e}^{\frac{v_\_{Diode}}{NV_\_{T}}}-1 \right) = C_\_{L} \dd{v_\_{OUT}}{t} + \frac{v_\_{OUT}}{R_\_{L}}
\label{eq:pd-current-node}.
\end{equation}

In the following, all voltages are separated into a \gls{DC} part and a complex \gls{RF} part at $\omega_\_{C}$. The \gls{RF} voltage applied to the diode can be approximated by linearizing the diode, yielding the transmission factor

\begin{equation}
 K = \frac{V_\_{D,RF}}{V_\_{IN,RF}} = \frac{R_\_{D,diff}}{R_\_{D,diff} + R_\_{L} / \left(1 + \j\omega_\_{C} C_\_{L}R_\_{L}\right) }
\label{eq:pd-vd-rfpart}
\end{equation}

in the complex pointer domain, with the differential resistance of the diode at the operating point

\begin{equation}
 R_\_{D,diff} = \left. \dd{V}{I} \right|_{V_\_{D,DC}} = \frac{NV_\_{T}}{I_\_{S}}\_{e}^{-\frac{V_\_{D,DC}}{NV_\_{T}}}.
\label{eq:pd-r-diff}
\end{equation}

For the chosen diode at $V_\_{D,DC}=\qty{0}{\volt}$, the differential resistance is $R_\_{D,diff}=\qty{250}{\kilo\ohm}$. As $R_\_{D,diff} \gg R_\_{M}$ for typical values of $Z_\_{L}$ (e.g. \qty{50}{\ohm}), almost the complete incident power is absorbed by the matching resistor $R_\_{M}$, with the diode detector acting as a comparably high input impedance measurement device. Consequently, the diode is mainly sensitive to the incident voltage amplitude $A_\_{in}$ and not the incident power $P_\_{IN}$. Therefore, $R_\_{M}$ needs to be chosen carefully, as reflections of the incident wave lead to deviations in the voltage amplitude $A_\_{IN}$. $R_\_{D,diff} \gg R_\_{M}$ allows the full-wave detector utilized on the active magnonic chip carrier to be modeled as the superposition of two half-wave detectors. The \gls{DC} operating point of the diode is determined by both the input voltage amplitude $A_\_{IN}$ and the \gls{DC} output voltage $V_\_{OUT,DC}$, and thus changes with the applied input power. By neglecting the phase shift introduced by the transmission factor $K$, the voltage drop over the diode is

\begin{equation}
 v_\_{D} = A_\_{IN} \left|K\right| \sin\left(\omega_\_{C}t\right) - V_\_{OUT,DC}.
\label{eq:pd-vd}
\end{equation}

Neglecting the phase is permissible because only the amplitude $A_\_{IN}$ of the input signal at angular frequency $\omega_\_{C}$ is relevant in the following, since the power detector cannot resolve the input signal's phase. The output voltage of the power detection circuit can be approximated through a quasi-static approach. Through the non-linearity of the diode, the output voltage $v_\_{OUT}$ contains multiple frequency components $\omega = N\omega_\_{C}, N \in \Nnums$ and a \gls{DC} component. In the steady-state, the \gls{DC} output voltage $V_\_{OUT,DC}$ is constant and therefore the charge accumulated on $C_\_{L}$ over a single period of the input signal $T=2\uppi/\omega_\_{C}$ is equal to the charge removed over a single period. Consequently, the integral of the current $i_{C}$ over a single period $T$ equals zero. This quasi-static approach yields

\begin{equation}
0 = \int_0^T i_\_{C} \,dt = \int_0^T C_\_{L} \dd{v_\_{OUT}}{t} \,dt = \int_0^T I_\_{S} \left( \_{e}^{\frac{v_\_{D}}{NV_\_{T}}}-1 \right) - \frac{v_\_{OUT}}{R_\_{L}} \,dt.
\label{eq:pd-quasi-static-ansatz}
\end{equation}

Due to the integration over exactly one period and the fact that $v_\_{OUT}$ is composed as described above, only the \gls{DC} component remains. As a result, the self-discharge term can be expressed as

\begin{equation}
\int_0^T \frac{v_\_{OUT}}{R_\_{L}} \,dt = \frac{T}{R_\_{L}}V_\_{OUT,DC}.
\label{eq:pd-self-discharge-term}
\end{equation}

For the simplification of the integral over the diode term, first, $\exp\left(- V_\_{OUT,DC}/NV_\_{T}\right)$ is separated, and second, the exponential function is replaced with its series representation. All odd $a$ can be neglected, since their integrals over one period are zero. This results in

\begin{equation}
\begin{split}
&\int_0^T I_\_{S} \left[\exp\left(\frac{v_\_{D}}{NV_\_{T}}\right)-1 \right] \,dt \\
 =& I_\_{S} \int_0^T \left[\exp\left(\frac{A_\_{IN} \left|K\right| \sin\left(\omega_\_{C}t\right) - V_\_{OUT,DC}}{NV_\_{T}}\right)-1\right] \,dt \\
 =& I_\_{S} \exp\left(\frac{-V_\_{OUT,DC}}{NV_\_{T}}\right) \int_0^T \sum_{a=0}^\infty \frac{1}{a!}\left[\frac{A_\_{IN} \left|K\right| \sin\left(\omega_\_{C}t\right)}{NV_\_{T}}\right]^a \,dt - TI_\_{S} \\
 =& I_\_{S} \exp\left(\frac{-V_\_{OUT,DC}}{NV_\_{T}}\right) \int_0^T \sum_{a=0}^\infty \frac{1}{\left(2a\right)!}\left[\frac{A_\_{IN} \left|K\right| \sin\left(\omega_\_{C}t\right)}{NV_\_{T}}\right]^{2a} \,dt - TI_\_{S}.
\end{split}
\label{eq:pd-diode-term}
\end{equation}

Utilizing the series representation and the integrals over $\sin^2$ and $\sin^4$, the second-order term 

\begin{equation}
\beta_2 = \int_0^T \frac{1}{2}\left[\frac{A_\_{IN} \left|K\right| \sin\left(\omega_\_{C}t\right)}{NV_\_{T}}\right]^{2} \,dt = \frac{1}{4}T \left[\frac{A_\_{IN} \left|K\right|}{NV_\_{T}}\right]^{2}
\label{eq:pd-second-order-term}
\end{equation}

and the fourth-order term

\begin{equation}
\beta_4 = \int_0^T \frac{1}{24}\left[\frac{A_\_{IN} \left|K\right| \sin\left(\omega_\_{C}t\right)}{NV_\_{T}}\right]^{4} \,dt = \frac{3}{192}T \left[\frac{A_\_{IN} \left|K\right|}{NV_\_{T}}\right]^{4}
\end{equation}

can be determined. The ratio of the second- and fourth-order terms is used to validate the approximation that neglects fourth- and higher-order terms. With $|K| \leq 1$ due to the passivity of the circuit and an input amplitude of $A_\_{IN}\leq\qty{31.6}{\milli\volt}$ (equivalent to $P_\_{IN} \leq \qty{-20}{\dbm}$), this leads to

\begin{equation}
\frac{\beta_2}{\beta_4} = \frac{192}{12} \left[\frac{NV_\_{T}}{A_\_{IN} \left|K\right|}\right]^{2} \geq \frac{192}{12} \left[\frac{NV_\_{T}}{A_\_{IN}}\right]^{2} \geq 11.
\label{eq:pd-approximation-validation}
\end{equation}

Therefore, the fourth- and higher-order terms will be neglected, as they introduce only marginal error, especially for smaller input signals. Following these simplifications \eqref{eq:pd-vd}, \eqref{eq:pd-quasi-static-ansatz}, \eqref{eq:pd-self-discharge-term}, and \eqref{eq:pd-diode-term} can be summarized to the \gls{DC} output voltage

\begin{equation}
 V_\_{OUT,DC} = R_\_{L}I_\_{S} \left[\exp\left(-\frac{V_\_{OUT,DC}}{NV_\_{T}}\right) \left(1+\frac{1}{4} \left[\frac{A_\_{IN} \left|K\right|}{NV_\_{T}}\right]^{2}\right) -1\right] \propto R_\_{L}I_\_{S}\left[\frac{A_\_{IN}}{V_\_{T}}\right]^2,
\label{eq:pd-output-voltage}
\end{equation}

where the proportionality is valid for small output voltages $V_\_{OUT,DC} \ll NV_\_{T}$, which is the case especially for small input powers $P_\_{IN} \leq \qty{-20}{\dbm}$, as assumed above. Notably, $I_\_{S}$ and $N$ are diode parameters that can only be tuned by changing the diode model; the BAT15 is a good choice for this application. $R_\_{L}$ was chosen to be \qty{100}{\kilo\ohm} to provide a constant load for the circuit and to ensure optimal compatibility with the \gls{ADC} used. Also, the temperature voltage $V_\_{T}$ cannot be adjusted on the module without significant effort. $C_\_{L}$ was chosen to be \qty{1}{\nano\farad} to ensure that the output voltage is sufficiently dampened and does not contain any high-frequency components, while still allowing sufficiently fast response times to changing input voltage levels.

\begin{figure}[ht!]
\centering
\includegraphics{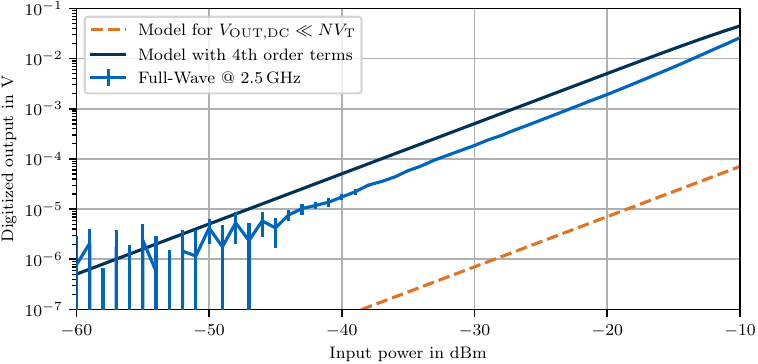}
\caption{\textbf{Characteristic of the power detection circuit.} DC output voltage $V_\_{OUT,DC}$ in volts versus the input power $P_\_{IN}$ at 2.5 GHz for the analytical model and the circuit measured with the ADC~\cite{TI-ADS131M02}. The analytical model utilizes the parameters of the BAT15-02EL Schottky diode extracted from the measured DC characteristic and $C_\_{L} = \qty{1}{\nano\farad}$, $R_\_{M} = \qty{50}{\ohm}$, and $R_\_{L} = \qty{100}{\kilo\ohm}$ like the implemented circuit. The measured data are offset-corrected using the calibration methodology described below.}
\label{fig:pd-simulation}
\end{figure}

\figref{fig:pd-simulation} compares the analytical model with the \gls{DC} output voltage of the implemented circuit measured by the \gls{ADC}~\cite{TI-ADS131M02}. The analytical model shows overall the same behavior as the measured circuit, although the measured circuit exhibits a lower output voltage by a constant linear factor. This can be explained by the fact that the analytical model does not account for parasitic effects in the circuit, potential standing-wave phenomena at the circuit's input, or the damping of the input signal as it reaches the power detection circuit. Below \qty{-50}{\dbm}, the ADC's sensitivity limit is reached, and thus the measured voltage rolls off. In the following calibration methodology, the analytical model is sufficient because the circuit's proportionality constant can be determined from a calibration measurement. Thus, the linear factor between the analytical model and the measured circuit does not influence the calibration methodology.

\subsection{Difference-Based Measurement Methodology for Power Detector Measurements}

The goal of the methodology is to determine the proportionality constant $\kappa$ of the power detection circuit and eliminate any DC offsets inherent to the circuit and ADC. In accordance with \eqref{eq:pd-output-voltage}, the output voltage of the power detection circuit can be written as

\begin{equation}
 V_\_{OUT,DC} = \kappa P_\_{IN} + V_\_{offset},
 \label{eq:pd-output-voltage-linear}
\end{equation}

with the DC offset voltage $V_\_{offset}$ and the proportionality constant $\kappa$, which can be expressed as

\begin{equation}
 \kappa \propto \eta \frac{R_\_{L}I_\_{S}}{V_\_{T}^2}.
 \label{eq:pd-proportionality-constant}
\end{equation}

The load resistance $R_\_{L}$, reverse saturation current $I_\_{S}$, and damping factor $\eta$ can be assumed to be constant over the measurement time, while the temperature voltage $V_\_{T}$ the ambient temperature influences and thus can change over time. The damping factor $\eta$ is introduced to account for standing-wave phenomena and the damping of the input signal before it reaches the power detection circuit. In the case of the active magnonic chip carrier, $\eta$ includes the damping of the input signal through external cables, the connector to the board, the multiplexing circuitry, and the bond wires. Given the temperature voltage $V_\_{T} = k_\_{B}T/e$, the proportionality constant $\kappa$ is inversely proportional to the square of the absolute temperature $T$ in Kelvin. It can be assumed that the temperature of the circuit only varies in the temperature window between \qty{20}{\celsius} and \qty{55}{\celsius}. This change relates to a maximum change of the proportionality constant $\kappa$ of about $\pm \qty{1}{\decibel}$, which is small and therefore can be neglected in the presented case given the achieved dynamic range of \qty{40}{\decibel}. Thus, the proportionality constant $\kappa$ can be assumed to remain constant over the measurement time.

To eliminate $V_\_{offset}$ and account for its time-varying behavior arising from circuit imperfections and ADC non-idealities, a difference-based measurement methodology is proposed. Thus, for each measurement, the output voltage of the power detection circuit is measured for two different input powers $P_\_{IN}$ and $P_\_{IN,Ref}$, which leads to the output voltages $V_\_{OUT,DC}$ and $V_\_{OUT,DC,Ref}$. The difference between the two output voltages can be expressed as

\begin{equation}
 \Delta V_\_{OUT,DC} = V_\_{OUT,DC} - V_\_{OUT,DC,Ref} = \kappa (P_\_{IN} - P_\_{IN,Ref}).
 \label{eq:pd-difference-voltage}
\end{equation}

The determination of the proportionality constant $\kappa$ can be achieved by measuring a sweep of the input power $P_\_{IN}$. For each point the output voltage $V_\_{OUT,DC}$ is measured for both the corresponding input power value and a reference input power $P_\_{IN,Ref}$, which is chosen in the lower range of the resolvable input power of the circuit. By utilizing the measured difference $\Delta V_\_{OUT,DC}$ and the known difference in input power $\Delta P_\_{IN} = P_\_{IN} - P_\_{IN,Ref}$, the proportionality constant $\kappa$ can be determined through a linear regression of the measured data. This is used to perform the input-power sweeps shown in the power detector characterization.

For the \gls{SW} measurements, the proportionality constant $\kappa$ is first determined via a power sweep using the reference channel (multiplexing selects only the reference channel). Second, the actual \gls{SW} measurement is performed by recording, for each frequency point, the output voltages of the \gls{SW} channel under test and the reference channel, with input powers $P_\_{IN,SW}$ and $P_\_{IN,Ref}$, respectively. For this, a variable-remote-controllable RF input source and the on-board multiplexing circuit are used, so that no manual intervention is required. Lastly, the difference in output voltage $\Delta V_\_{OUT,DC}$ is then used to determine the difference in insertion loss between the \gls{SW} channel under test and the reference channel through using \eqref{eq:pd-difference-voltage} with the determined $\kappa$. Note that the fitting of $\kappa$ in this case is only necessary to determine the difference in insertion loss quantitatively. In a case of a binary decision threshold $P_\_{IN,Ref}$, a simple comparison of the two output voltages would be sufficient to decide. To reduce circuit complexity, the reference channel could be tuned to a specific insertion loss, so that the power detection circuit's output voltage is above or below a certain threshold for the \gls{SW} channel under test. This would allow a straightforward binary decision with an analog comparator, without requiring an ADC or any post-processing.

\end{document}